\documentclass[journal]{IEEEtran}
\usepackage{acro}
\DeclareAcronym{simo}{
  short = SIMO,
  long  = single-input-multiple-output
}

\DeclareAcronym{mimo}{
  short = MIMO,
  long  = multiple-input multiple-output
}

\DeclareAcronym{dmimo}{
  short = D-MIMO,
  long  = distributed multiple-input multiple-output
}

\DeclareAcronym{ap}{
  short = AP,
  long  = access point
}

\DeclareAcronym{ue}{
  short = UE,
  long  = user equipment
}

\DeclareAcronym{mpc}{
  short = MPC,
  long  = multipath component
}

\DeclareAcronym{aoa}{
  short = AoA,
  long  = angle of arrival
}

\DeclareAcronym{aod}{
  short = AoD,
  long  = angle of departure
}

\DeclareAcronym{lcs}{
  short = LCS,
  long  = local coordinate system
}

\DeclareAcronym{gcs}{
  short = GCS,
  long  = global coordinate system
}

\DeclareAcronym{kl}{
  short = KL,
  long  = Kullback--Leibler
}

\DeclareAcronym{elbo}{
  short = ELBO,
  long  = evidence lower bound
}

\DeclareAcronym{em}{
  short = EM,
  long  = expectation-maximization
}

\DeclareAcronym{cavi}{
  short = CAVI,
  long  = Coordinate Ascent Variational Inference 
}

\DeclareAcronym{ml}{
  short = ML,
  long  = maximum-likelihood
}

\DeclareAcronym{sic}{
  short = SIC,
  long  = successive interference cancellation
}

\DeclareAcronym{pcrlb}{
  short = PCRLB,
  long  = posterior Cramér--Rao lower bound
}

\DeclareAcronym{upa}{
  short = UPA,
  long  = uniform planar array
}

\DeclareAcronym{snr}{
  short = SNR,
  long  = signal-to-noise ratio
}

\DeclareAcronym{rmse}{
  short = RMSE,
  long  = root mean square error
}

\DeclareAcronym{map}{
  short = MAP,
  long  = maximum a posteriori
}
\DeclareAcronym{sage}{
  short = SAGE,
  long  = space-alternating generalized expectation-maximization
}
\DeclareAcronym{rimax}{
  short = RIMAX,
  long  = Richter's maximization
}

\DeclareAcronym{fim}{
  short = FIM,
  long  = Fisher Information Matrix
}

\DeclareAcronym{lidar}{
  short = LiDAR,
  long  = light detection and ranging
}

\DeclareAcronym{bs}{
  short = BS,
  long  = base station
}

\DeclareAcronym{mcd}{
  short = MCD,
  long  = MPC distance
}

\DeclareAcronym{5g}{
  short = 5G,
  long  = fifth-generation
}

\DeclareAcronym{pdp}{
  short = PDP,
  long  = power delay profile
}

\DeclareAcronym{los}{
  short = LoS,
  long  = line-of-sight
}

\DeclareAcronym{nlos}{
  short = NLoS,
  long  = non-\ac{los}
}

\DeclareAcronym{vbi}{
  short = VBI,
  long  = variational Bayesian inference
}

\DeclareAcronym{bmcb}{
  short = BMCB,
  long  =  Bayesian Miller-Chang bound
}

\DeclareAcronym{bic}{
  short = BIC,
  long  =  Bayesian information criterion
}

\usepackage{amssymb,amsmath,bm}
\usepackage{graphicx}
\usepackage{subfig}
\usepackage{stfloats}
\usepackage{MnSymbol}
\usepackage{enumitem}
\usepackage{pdfpages}
\usepackage{cite}
\DeclareMathSizes{10}{9.6}{7}{5}
\usepackage{tikz}
\usepackage{xcolor}
\newcommand{\transform}{^{\mathrm{T}}}
\newcommand{\hermitian}{^{\mathrm{H}}}
\newcommand{\RedLine}{%
  \tikz[baseline=-0.7 ex]
    \draw[red,line width=1pt]
      (0,0)--(1.2em,0);%
}
\newcommand{\GrayLine}{%
  \tikz[baseline=-0.7 ex]
    \draw[color={rgb,1:red,0.7;green,0.67;blue,0.7},line width=1pt]
      (0,0)--(1.2em,0);%
}

\newcommand{\GrayDashed}{%
  \tikz[baseline=-0.7ex]
    \draw[gray!70, line width=1pt, dashed]
      (0,0) -- (1.2em,0);%
}

\newcommand{\PaperTitle}{Simultaneous Multipath Estimation and Physical Cluster Identification
for Distributed MIMO Channel Characterization}

\IEEEoverridecommandlockouts

\ifCLASSINFOpdf
\else
\fi

\begin{document}
\bstctlcite{IEEEexample:BSTcontrol}
%
\title{ \PaperTitle }

%

\author{Yingjie~Xu,~\IEEEmembership{Student Member,~IEEE},
Xuesong~Cai,~\IEEEmembership{Senior Member,~IEEE}, 
        Sara~Willhammar,~\IEEEmembership{Member,~IEEE}, and~Fredrik~Tufvesson,~\IEEEmembership{Fellow,~IEEE}%
\thanks{
 The work is supported by the strategic research area ELLIIT and by the Vinnova competence center NextG2Com, grant number 2023-00541.

Y.~Xu, S.~Willhammar, and F.~Tufvesson are with the Department of Electrical and Information Technology, Lund University, Lund, Sweden (e-mail: \{yingjie.xu, sara.willhammar, fredrik.tufvesson\}@eit.lth.se).
X. Cai is with the State Key Laboratory of Photonics and
Communications, School of Electronics, Peking University, Beijing, 100871,
P. R. China (email: xuesong.cai@pku.edu.cn).

}}

%
%

\markboth{Journal of \LaTeX\ Class Files,~Vol.~xx, No.~x, December~2024}%
{Shell \MakeLowercase{\textit{et al.}}: Bare Demo of IEEEtran.cls for IEEE Journals}
%



\maketitle

\begin{abstract}
Distributed multiple-input multiple-output~(D-MIMO) is envisioned as a key paradigm for next-generation wireless systems. For D-MIMO channel characterization, existing multipath component (MPC) estimation and clustering methods have yet to jointly address physical-domain clustering, common cluster identification, and the mutual enhancement of MPC estimation and clustering. This hinders the characterization of multi-link MPCs and clusters in a physically interpretable and spatially consistent manner.  
To this end, this paper develops a variational Bayesian inference approach for simultaneous multi-link MPC estimation and clustering, with the latter explicitly identifying physical clusters and localizing common clusters without prior knowledge of the environment.
The approach models
all unknown MPC and cluster parameters probabilistically within a hierarchical Bayesian framework. Under a mean-field approximation, a variational expectation-maximization~(EM) algorithm is derived to iteratively update their variational posteriors. 
 A practical initialization procedure is further developed, in which common clusters are successively detected by non-coherently combining matched-filtered signals across links. Numerical results using synthetic channels demonstrate that the proposed algorithm achieves higher estimation accuracy than conventional multipath estimation methods particularly at low SNR, provides improved clustering performance for closely spaced clusters, and attains cluster localization accuracy approaching the theoretical bounds. Validation using real-world D-MIMO channel measurements further demonstrates physically consistent MPC and cluster estimates.

\end{abstract}

%
\IEEEpeerreviewmaketitle

\section{Introduction}

\Ac{dmimo}\acuse{mimo} is envisioned as a key paradigm for next-generation wireless systems. By distributing \acp{bs} or \acp{ap} over a wide geographical area, it provides more uniform coverage and better system performance~\cite{ngo2017cell,ammar2021user}. 
Designing such systems requires a thorough understanding of the underlying propagation channels, as well as accurate channel models that capture their characteristics.

Compared with conventional single-link propagation channels, \ac{dmimo} channels exhibit several key characteristics: \emph{1)} The channels of different \ac{ap} links are often correlated, implying that each link should not be characterized independently. \emph{2)} The \acp{ap} jointly form a virtual array with a large aperture, over which the angles and delays of \acp{mpc} vary across \acp{ap} following the spherical wavefront. \emph{3)} Different \acp{ap} may observe different scatterers, and even the same scatterer may contribute significantly different powers to different \acp{ap}, leading to spatial non-stationarity. Although the latter two have also been observed in massive \ac{mimo} channels~\cite{gao2013massive}, they become more pronounced in \ac{dmimo} channels due to the larger \ac{ap} separations. From a propagation perspective, these characteristics are closely associated with the physical scatterers in the environment, which are commonly represented by physical \emph{clusters} in existing channel models~\cite{liu2012cost}. Specifically, inter-link correlation arises because \acp{mpc} arriving at different \acp{ap} may undergo similar propagation processes by interacting with the same or closely spaced scatterers. Such \acp{mpc} from different links can form \emph{common clusters}\footnote{Note that a common cluster comprises MPCs associated with at least
two distinct channel links, rather than necessarily with all links~\cite{xu2026interacting}.} shared across multiple channel links~\cite{xu2026interacting}. The spherical wavefronts of scattered \acp{mpc} are governed by the relative geometry between each cluster and the \acp{ap}, whereas spatial non-stationarity arises from the limited spatial visibility of each cluster, typically characterized by its associated visibility region. Consequently, accurately capturing these channel characteristics in a physically interpretable manner calls for direct characterization of the \acp{mpc} with their underlying physical clusters. 



To this end, the extraction of \acp{mpc} and clusters from channel measurements constitutes a fundamental step. Typical multipath estimation methods rely on high-resolution parameter estimation algorithms, e.g., \ac{sage}~\cite{fleury1999channel}, \ac{rimax}~\cite{richter2005estimation}, and Bayesian approaches~\cite{shutin2011sparse,grebien2024super}, and existing clustering methods generally employ KPowerMeans~\cite{czink2006framework}, density-based~\cite{M.Ester1996,he2017kernel}, \ac{mcd}-based~\cite{cai2020dynamic}, and other heuristic approaches~\cite{chen2022framework,gao2026novel}. For \ac{dmimo} channel characterization, one may apply these approaches to individual links independently. Although straightforward, such link-wise approaches are limited to parameter-domain clustering, which merely yields groups of MPCs with similar parameters (e.g., delays and angles) without explicitly identifying their underlying physical clusters, thereby hindering spatially consistent and physically interpretable characterization of \ac{dmimo} channels.

Recent efforts have been reported in~\cite{hong2022joint,jing2023measurement} toward the identification of physical clusters. Specifically, the \ac{mpc} parameters and their associated scattering points are jointly estimated. Physical-domain clustering is then performed according to the spatial proximity of the estimated scattering points, thereby characterizing physical clusters as `cluster-of-scatterers'. The methods rely on the high spatial resolution of massive MIMO arrays to localize the scattering point of each \ac{mpc}, which may not be sufficiently resolved in \ac{dmimo} systems due to the limited array aperture at each \ac{ap}. Even with a large virtual array formed by distributed APs, the common scattering point assumption in~\cite{hong2022joint,jing2023measurement} becomes restrictive, as paths from different APs may interact with distinct regions of the same scatterer. Furthermore, the methods~\cite{hong2022joint,jing2023measurement} are originally designed for single-link channels, and their extension to multi-link \ac{dmimo} channels, particularly with the identification of common clusters, requires further investigation.
Alternatively, the methods in~\cite{xu2026interacting,poutanen2011multi} first trace each MPC back to its interacting point and subsequently identify different groups of interacting objects and their associated \acp{mpc} from different links. Such methods naturally enable physical-domain clustering and common cluster identification, but require prior knowledge of the environment layout to localize the interacting points. Moreover, multipath estimation and clustering are treated as separate procedures, overlooking the inherent geometric coupling among MPCs across different links through their underlying physical clusters. As demonstrated later, exploiting such coupling through joint estimation and clustering enables information sharing across links, thereby improving \ac{mpc} estimation by leveraging cluster estimates.

In summary, \ac{dmimo} channel modeling requires physically interpretable \ac{mpc} and cluster characterization. An approach that jointly addresses physical-domain clustering, common cluster identification, and mutual enhancement of multipath estimation and clustering is still lacking in the literature. To bridge this gap, this paper develops a \ac{vbi}-based algorithm for simultaneous multi-link \ac{mpc} estimation and physical clustering, in
which the latter naturally accomplishes the identification and localization of common clusters without any environment prior. The main contributions and novelties of this paper include:
\begin{itemize}
    \item We introduce a hierarchical Bayesian model for \ac{dmimo} channels that integrates all parameters of interest at the signal, \ac{mpc}, and cluster levels into a unified probabilistic framework. An appealing feature is the explicit characterization of path-to-cluster association variables, which capture the probabilistic dependencies between \acp{mpc} from multiple links and their associated clusters, including both link-specific and common clusters. 
    \item We formulate simultaneous multipath estimation and physical clustering as joint posterior inference over the \ac{mpc} parameters, the path-to-cluster associations, and the cluster parameters. For tractability, the variational posterior of all unknown parameters is derived through a mean-field approximation. A variational \ac{em} framework is further developed for iterative posterior inference, in which the variational E-step performs Bayesian estimation of the \ac{mpc}-level variational distributions, while the variational M-step refines the unknown cluster-level parameters. For the identified common clusters, the variational M-step naturally enables their localization.
    \item We design a practical strategy for initializing the \ac{mpc} variational distributions and cluster states. In particular, common clusters are successively detected and initialized by jointly processing the matched-filtered observations across multiple \acp{ap}, providing a reliable initial guess for the variational EM iterations.
    \item We derive the corresponding theoretical performance bounds and validate the proposed method using both synthetic and measured \ac{dmimo} channels, confirming that it yields physically consistent \ac{mpc} and cluster estimates.
\end{itemize}
The proposed approach improves upon existing methods in three aspects. \emph{1)} Rather than separating \ac{mpc} estimation and clustering, the proposed method exploits cluster-level geometric information to, in turn, reduce the uncertainty in \ac{mpc} estimation, particularly when single-link observations are insufficiently informative. \emph{2)} The proposed algorithm estimates the probability distributions of \ac{mpc} parameters rather than their point estimates as in~\cite{fleury1999channel,cai2019complexity,semper2023high,wang2020enabling}, thereby explicitly accounting for and propagating the associated uncertainty. \emph{3)} Unlike parameter-domain clustering in~\cite{czink2006framework,M.Ester1996,gao2026novel}, the proposed method identifies physical clusters with interpretable propagation mechanisms. In particular, cluster visibility across links is naturally captured through continuous variations in cluster power rather than binary visibility indicators~\cite{tang2024joint,huang2025joint}, providing a spatially consistent characterization of cluster visibility and the resulting spatial non-stationarity.

The remainder of this paper is organized as follows. Section~II introduces the considered channel model and Bayesian probabilistic models, followed by the problem formulation in Section~III. Section~IV presents the proposed algorithm. Validation using synthetic and measured channels is provided in Sections~V and~VI, respectively. Section~VII concludes the paper.
\section{System and Signal Models}

\subsection{Multi-Link Channel Model}
Consider an uplink \ac{dmimo} system comprising $M$ spatially distributed \acp{ap}, each equipped with a dual-polarized array of $N_{\mathrm{R}}$ antenna ports, and a \ac{ue} equipped with a dual-polarized array of $N_{\mathrm{T}}$ antenna ports. The \ac{ue} transmits sounding signals to the \acp{ap} through a multipath propagation environment. The measured channel response of the $m$-th \ac{ap}--\ac{ue} link is expressed as
\begin{equation}
    \boldsymbol{y}_m = \sum_{\ell=1}^{\mathcal{L}_m} \boldsymbol{B}(\boldsymbol{\theta}_{m,\ell})\boldsymbol{\alpha}_{m,\ell} + \boldsymbol{w}_m \in \mathbb{C}^{N_{\mathrm{R}}N_{\mathrm{T}}N_{f}},
    \label{eq:channel model1}
\end{equation}
where $\mathcal{L}_m$ is the number of \acp{mpc} on the link, $N_f$ is the number of frequency samples, and $\boldsymbol{w}_m$ denotes the additive noise. Each \ac{mpc} is characterized by its structural parameters $\boldsymbol{\theta}_{m,\ell}=[\tau_{m,\ell},\boldsymbol{\Omega}^{\mathrm{R}}_{m,\ell},\boldsymbol{\Omega}^{\mathrm{T}}_{m,\ell}]^{\transform}$ and polarimetric amplitudes $\boldsymbol{\alpha}_{m,\ell}=[\alpha^{\mathrm{VV}}_{m,\ell},\alpha^{\mathrm{HV}}_{m,\ell},\alpha^{\mathrm{VH}}_{m,\ell},\alpha^{\mathrm{HH}}_{m,\ell}]^{\transform}$, where $\tau_{m,\ell}$ is the propagation delay, and $\boldsymbol{\Omega}^{\mathrm{R}}_{m,\ell}=[\theta^{\mathrm{R}}_{m,\ell},\phi^{\mathrm{R}}_{m,\ell}]^{\transform}$ and $\boldsymbol{\Omega}^{\mathrm{T}}_{m,\ell}=[\theta^{\mathrm{T}}_{m,\ell},\phi^{\mathrm{T}}_{m,\ell}]^{\transform}$ denote the \ac{aoa} and \ac{aod}, respectively, with $\theta$ and $\phi$ being the elevation (zenith) and azimuth angles. All angles are defined in the \ac{lcs} of the \ac{ue} or the respective \ac{ap}. Accordingly, the basis matrix in~\eqref{eq:channel model1} is given by
\begin{equation}
    \boldsymbol{B}(\boldsymbol{\theta}_{m,\ell}) = \big[\boldsymbol{b}_{\mathrm{VV}},\ \boldsymbol{b}_{\mathrm{HV}},\ \boldsymbol{b}_{\mathrm{VH}},\ \boldsymbol{b}_{\mathrm{HH}}\big],
\end{equation}
with $\boldsymbol{b}_{pq} = \boldsymbol{b}_{\mathrm{R}_p}(\boldsymbol{\Omega}^{\mathrm{R}}_{m,\ell}) \otimes \boldsymbol{b}_{\mathrm{T}_q}(\boldsymbol{\Omega}^{\mathrm{T}}_{m,\ell}) \otimes \boldsymbol{b}_{\tau}(\tau_{m,\ell})$ for $p,q\in\{\mathrm{V},\mathrm{H}\}$. Here, $\otimes$ denotes the Kronecker product, $\boldsymbol{b}_{\tau}(\tau_{m,\ell}) = [e^{-j2\pi f_1 \tau_{m,\ell}},\ldots,e^{-j2\pi f_{N_f} \tau_{m,\ell}}]^{\transform}\in\mathbb{C}^{N_f}$, and $\boldsymbol{b}_{\mathrm{R}_{p}}(\cdot)\in\mathbb{C}^{N_{\mathrm{R}}}$ and $\boldsymbol{b}_{\mathrm{T}_{q}}(\cdot)\in\mathbb{C}^{N_{\mathrm{T}}}$ denote the responses of the \ac{ap} and \ac{ue} arrays to $p$- and $q$-polarized fields, respectively.

\subsection{Probabilistic Models}
\subsubsection{AP states} The state vector of the $m$-th~\ac{ap}, denoted by $\boldsymbol{x}^{\mathrm{ap}}_m$, comprises its 3D position $\boldsymbol{p}^{\mathrm{ap}}_m$ and orientation $\boldsymbol{r}^{\mathrm{ap}}_m$, i.e., $\boldsymbol{x}^{\mathrm{ap}}_m=[\boldsymbol{p}^{\mathrm{ap}}_m,\boldsymbol{r}^{\mathrm{ap}}_m]\transform$. For simplicity, the orientation of each~\ac{ap} is assumed to uniquely determine its~\ac{lcs}. In this work, the \ac{ap} states are assumed to be known.
\begin{figure}[t!]
     \centering
     {\includegraphics[width=0.45\textwidth]{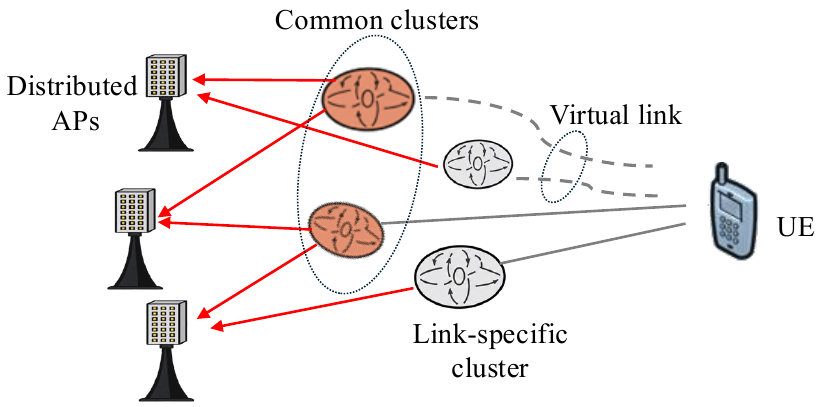}}
     \caption{Illustration of common and link-specific clusters in \ac{dmimo} channels, with emphasis on the last-hop (\ac{ap}-side) clusters. The propagation link `\protect\RedLine' denotes the last-hop propagation, while `\protect\GrayLine' denotes the residual propagation. The virtual link `\protect\GrayDashed' indicates that additional propagation and/or scattering interactions occur before the signal reaches the last-hop clusters.}
     \label{fig:dmimo_channels}
\end{figure}
\subsubsection{Cluster-level model}
 As discussed in Section~I, multi-link clustering amounts to grouping \acp{mpc} that originate from the same or nearby physical scatterers. From this perspective, we first decompose the overall propagation of each path into two parts: the propagation from its last-hop scatterer to the \ac{ap}, referred to as the last-hop propagation, and the propagation preceding the last-hop scatterer, referred to as the residual propagation. A cluster thus contains a group of \acp{mpc} that interact with the same or closely spaced last-hop scatterers and exhibit similar residual propagation. Both common and link-specific clusters may exist in \ac{dmimo} channels, distinguished by whether their \acp{mpc} come from different links or a single link, as illustrated in Fig.~\ref{fig:dmimo_channels}. Hereafter, the term ``cluster'' may also directly refer to the associated last-hop scatterers when no ambiguity arises.



Let $\mathcal{C}^{(0)}=\{c_{1}^{(0)},...,c^{(0)}_{K_0} \}$ with $|\mathcal{C}^{(0)}|=K_0$ denote the set of common clusters visible in multiple AP--UE links, and $\mathcal{C}^{(m)}=\{c_{1}^{(m)},...,c_{K_m}^{(m)}\}$ with $|\mathcal{C}^{(m)}|=K_m$ denote the set of link-specific clusters exclusively associated with the $m$-th AP--UE link. Then the overall cluster set is defined as $\mathcal{C} =  \mathcal{C}^{(0)} \cup \mathcal{C}^{(1)}\cup\cdots\cup\mathcal{C}^{(M)}$ with $|\mathcal{C}| = K=\sum_{m=0}^{M}K_m$.
 The $k$-th common cluster (or link-specific cluster in the $m$-th AP--UE link) is characterized by its cluster center $\boldsymbol{\kappa}^{(0)}_k$ (or $\boldsymbol{\kappa}^{(m)}_k$) and cluster spread $\boldsymbol{q}^{(0)}_k$ (or $\boldsymbol{q}^{(m)}_k$). The cluster center is defined as $\boldsymbol{\kappa}^{(0)}_k=[\boldsymbol{p}^{(0)}_k,\tau^{\text{re},(0)}_k,\boldsymbol{\Omega}_{k}^{\rm{T},(0)}]\transform$, where $\boldsymbol{p}^{(0)}_k$ denotes the spatial center of the associated scatterer, $\tau^{\text{re},(0)}_k$ denotes the residual propagation delay preceding the scatterer, and $\boldsymbol{\Omega}_{k}^{\rm{T},(0)}$ is the \ac{aod} at the \ac{ue} side.  The cluster spread, defined by the covariance matrix $\boldsymbol{q}^{(0)}_k\in \mathbb{R}^{6\times6}$, characterizes the intra-cluster dispersion with respect to the center $\boldsymbol{\kappa}^{(0)}_k$.  

The cluster center and spread introduced above are defined in the global spatial domain and can be mapped into the local \ac{mpc}-parameter domain of each \ac{ap}, i.e., the delay-angle domain, hereafter referred to as the local domain.
Specifically, for the $k$-th common or link-specific cluster with center $\boldsymbol{\kappa}_k^{(0/m)}$ and spread $\boldsymbol{q}_k^{(0/m)}$, its local-domain center and spread observed at the $m$-th \ac{ap} are given by $\widetilde{\boldsymbol{\kappa}}_{m,k}^{(0/m)}=[\widetilde{\tau}_{m,k}^{(0/m)},\widetilde{\boldsymbol{\Omega}}_{m,k}^{\rm{R},(0/m)},\widetilde{\boldsymbol{\Omega}}_{m,k}^{\rm{T},(0/m)}]^{\transform}=\mathcal{G}_{\boldsymbol{\kappa}}(\boldsymbol{\kappa}_k^{(0/m)},\boldsymbol{x}^{\text{ap}}_m)\in \mathbb{R}^{5}$ and $\widetilde{\boldsymbol{q}}_{m,k}^{(0/m)}=\mathcal{G}_{\boldsymbol{q}}(\boldsymbol{\kappa}_k^{(0/m)},\boldsymbol{q}_k^{(0/m)},\boldsymbol{x}^{\text{ap}}_m)\in \mathbb{R}^{5\times5}$. The mappings $\mathcal{G}_{\boldsymbol{\kappa}}(\cdot)$ and $\mathcal{G}_{\boldsymbol{q}}(\cdot)$ are derived in Appendix~\ref{appendix:definition of the mapping relations}.
 By stacking the cluster center and spread, we define the global-domain and local-domain state representations of a cluster as $\boldsymbol{c}_{k}^{(0/m)}:=\left(\boldsymbol{\kappa}_k^{(0/m)},\boldsymbol{q}_k^{(0/m)}\right)$ and $\widetilde{\boldsymbol{c}}_{m,k}^{(0/m)}:=\left(\widetilde{\boldsymbol{\kappa}}_{m,k}^{(0/m)},\widetilde{\boldsymbol{q}}_{m,k}^{(0/m)}\right)$, respectively. We recall that the local-domain representations $\widetilde{\boldsymbol{c}}_{1,k}^{(0)},\ldots,\widetilde{\boldsymbol{c}}_{M,k}^{(0)}$ of a common cluster generally differ across links, since each \ac{ap} observes the cluster from its own geometric reference. For a link-specific cluster, its local-domain representation $\widetilde{\boldsymbol{c}}_{m,k}^{(m)}$ is further abbreviated as $\widetilde{\boldsymbol{c}}_{k}^{(m)}$, since the cluster is associated exclusively with the corresponding $m$-th AP--UE link.

\subsubsection{\ac{mpc}-level model}
Let $\Gamma_{m,\ell}$ denote the path-to-cluster association variable of the $\ell$-th \ac{mpc} on the $m$-th \ac{ap}--\ac{ue} link, where $\Gamma_{m,\ell}=c_k$ indicates that the \ac{mpc} belongs to cluster $c_k$. Since an \ac{mpc} can only belong to a common cluster or a link-specific cluster of its own link, the prior of $\Gamma_{m,\ell}$ is given by
\begin{equation}
p(\Gamma_{m,\ell}=c_k)=
\begin{cases}
r_{m,\ell}^{(0,k)}, & c_k\in\mathcal{C}^{(0)},\\
r_{m,\ell}^{(m,k)}, & c_k\in\mathcal{C}^{(m)},\\
0, & \text{otherwise},
\end{cases}
\label{eq:association_prior}
\end{equation}
where $r_{m,\ell}^{(0,k)}$ and $r_{m,\ell}^{(m,k)}$ are the prior probabilities of assigning the \ac{mpc} to the $k$-th common cluster and the $k$-th link-specific cluster of the $m$-th link, respectively.
For analytical tractability, the intra-cluster distribution in the \ac{mpc}-parameter domain is further modeled as Gaussian, consistent with the assumption adopted in the COST2100 channel model~\cite{liu2012cost}. Specifically, given that a path $\ell$ belongs to the cluster $c_k$, the path parameter follows
\begin{equation}
    \boldsymbol{\theta}_{m,\ell}|(\Gamma_{m,\ell}=c_k \in \mathcal{C}^{(0/m)}) \sim \mathcal{N}\left(\boldsymbol{\theta}_{m,\ell};\widetilde{\boldsymbol{\kappa}}_{m,k}^{(0/m)},\widetilde{\boldsymbol{q}}_{m,k}^{(0/m)}\right) .
    \label{eq: prior_theta}
\end{equation}
Following~\cite{shutin2011sparse}, the path amplitudes $\boldsymbol{\alpha}_{m,\ell}$ are assigned a prior distribution given by
\begin{equation}
    \boldsymbol{\alpha}_{m,\ell} \sim \mathcal{CN}(\boldsymbol{\alpha}_{m,\ell};\boldsymbol{0},\boldsymbol{q}_{m,\ell}^{\boldsymbol{\alpha}}),
    \label{eq: prior_alpha}
\end{equation}
where $\boldsymbol{q}_{m,\ell}^{\boldsymbol{\alpha}}$ denotes a prior covariance matrix of $\boldsymbol{\alpha}_{m,\ell}$.
\subsubsection{Signal-level model}
The noise $\mathbf{w}_m$ in~\eqref{eq:channel model1} is modeled as zero-mean circularly symmetric complex AWGN with covariance matrix $\boldsymbol{\gamma}_m$. We further assume that $\mathbf{w}_m$ is independent across \acp{ap} and stationary over the measured bandwidth and time snapshots. The covariance matrix is parameterized as $\boldsymbol{\gamma}_{m}=\lambda_{m}^{-1}\boldsymbol{I}$, where $\lambda_{m}$ denotes the unknown noise precision. We assign the following prior to $\lambda_m$
\begin{equation}
    p(\lambda_m) = \text{Gamma}(\lambda_m; a_{m}^{\lambda},b_m^{\lambda}),
    \label{eq:prior_noise}
\end{equation}
where $a_{m}^{\lambda}$ and $b_m^{\lambda}$ denote the shape and rate parameters, respectively. Based on~\eqref{eq:channel model1}, the likelihood of $\boldsymbol{y}_m$ is given by
\begin{equation}
\begin{split}
p\!(\boldsymbol{y}_m|\boldsymbol{\theta}_{m,1:\mathcal{L}_m},&\boldsymbol{\alpha}_{m,1:\mathcal{L}_m},\lambda_m)\\
&= \mathcal{CN}\big(\boldsymbol{y}_m;\sum_{\ell=1}^{\mathcal{L}_m} \boldsymbol{B}(\boldsymbol{\theta}_{m,\ell})\boldsymbol{\alpha}_{m,\ell} , \gamma_m\big).
\end{split} 
\raisetag{20pt}
\label{eq:observation model}
\end{equation}

\section{Problem Formulation}
\begin{figure}[t!]
     \centering
     {\includegraphics[width=0.40\textwidth]{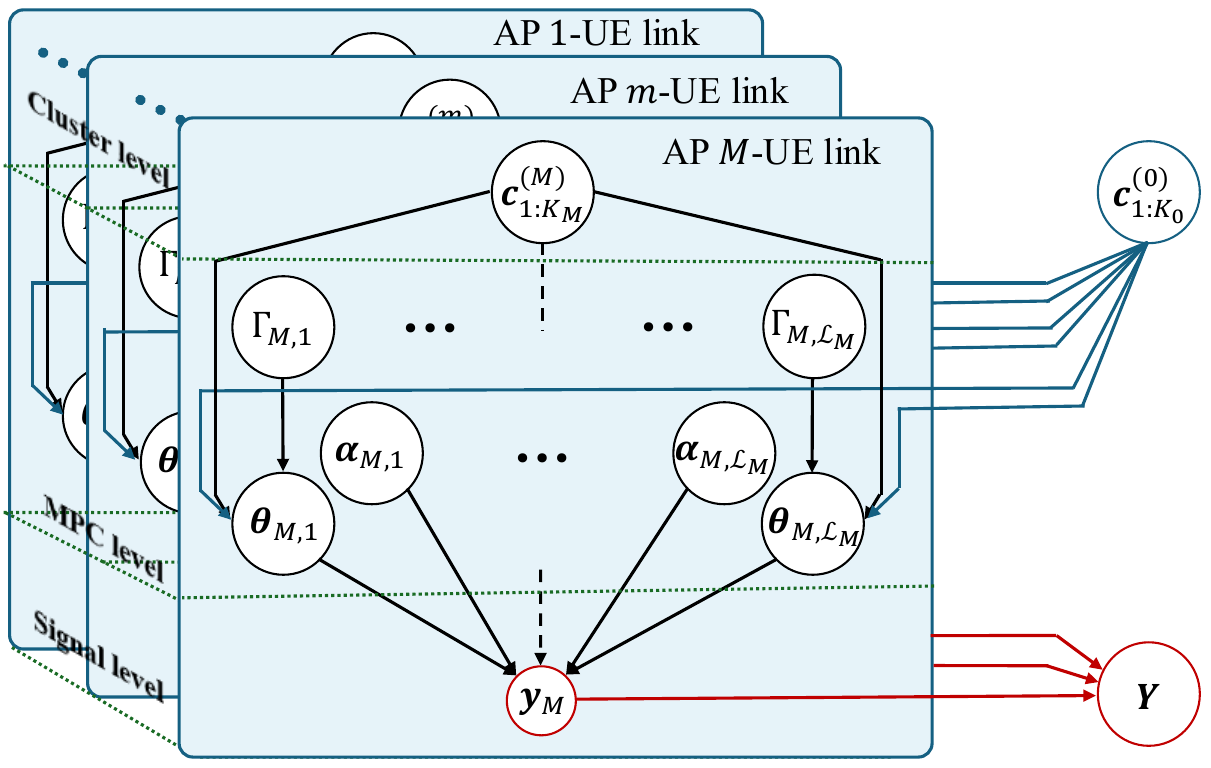}}
     \caption{Hierarchical Bayesian network representation of the joint multipath estimation and clustering problem.}
     \label{fig:Bayesian_network}
\end{figure}

Given the known AP states $\boldsymbol{X}^{\text{ap}}:=[\boldsymbol{x}_1^{\text{ap}},...,\boldsymbol{x}_M^{\text{ap}}]\transform$ and the observed/measured channel response $\boldsymbol{Y}:=[\boldsymbol{y}_1,...,\boldsymbol{y}_M]\transform$, our goal is to
jointly infer the \ac{mpc} structural parameters in all AP--UE links $\boldsymbol{\Theta}:=\{\boldsymbol{\theta}_{1,1:\mathcal{L}_1},...,\boldsymbol{\theta}_{M,1:\mathcal{L}_M} \}$ and the corresponding amplitudes $\boldsymbol{A}:=\{\boldsymbol{\alpha}_{1,1:\mathcal{L}_1},...,\boldsymbol{\alpha}_{M,1:\mathcal{L}_M}\}$. Meanwhile, multipath clustering is performed by inferring the path-to-cluster association variables $\boldsymbol{\Gamma}:=\{{\Gamma}_{1,1:\mathcal{L}_1},...,{\Gamma}_{M,1:\mathcal{L}_M}\}$, along with estimating unknown cluster states. Since the global-domain states of the clusters encode their spatial positions, their estimation can also be interpreted as cluster localization.
Note that the global-domain states of link-specific clusters cannot be uniquely inferred, since they are only observed from single links. Therefore, local-domain state vectors are estimated for the link-specific clusters instead. That is, the cluster states to be inferred include $\boldsymbol{X}^{\text{c}}:=\{\boldsymbol{c}^{(0)}_{1:K_0},\widetilde{\boldsymbol{c}}^{(1)}_{1:K_1},...,\widetilde{\boldsymbol{c}}^{(M)}_{1:K_M}\}$. 
For this joint estimation problem, the corresponding hierarchical Bayesian network is illustrated in Fig.~\ref{fig:Bayesian_network}. The resulting posterior pdf can be written as
\begin{equation}
\begin{aligned}
&p(\boldsymbol{\Theta},\boldsymbol{A},
\boldsymbol{\Gamma},\boldsymbol{X}^{\text{c}},\boldsymbol{\lambda}|\boldsymbol{Y})
\\
&\propto
p(\boldsymbol{Y}\mid\boldsymbol{\Theta},\boldsymbol{A},\boldsymbol{\lambda})
p(\boldsymbol{A})p(\boldsymbol{\lambda})
p(\boldsymbol{\Theta}\mid\boldsymbol{\Gamma},\boldsymbol{X}^{\text{c}})
p(\boldsymbol{\Gamma})
p(\boldsymbol{X}^{\text{c}})
\\
&\propto
p(\boldsymbol{X}^{\text{c}})
\prod_{m=1}^{M}
p\!\left(
\boldsymbol{y}_{m}
\mid
\boldsymbol{\theta}_{m,1:L_m},
\boldsymbol{\alpha}_{m,1:L_m}, 
\lambda_m
\right) 
p(\lambda_m)
\\
&\quad\times
\prod_{m=1}^{M}\prod_{\ell=1}^{L_m}
p(\boldsymbol{\alpha}_{m,\ell})
p\!\left(
\boldsymbol{\theta}_{m,\ell}
\mid
\Gamma_{m,\ell},\boldsymbol{X}^{\text{c}}
\right)
p(\Gamma_{m,\ell}),
\end{aligned}
\label{eq:joint posterior}
\end{equation}
where $\boldsymbol{\lambda}:=[\lambda_1,...,\lambda_M]\transform$ collects the unknown noise precision parameters, which are treated as nuisance parameters to be inferred. 
The parameters of interest can, in principle, be inferred by maximizing their respective marginal posterior distributions derived from \eqref{eq:joint posterior}. However, exact marginal posterior inference is analytically intractable, motivating the variational approximation developed next.
\section{Proposed Algorithm}
This section presents the proposed algorithm. We first approximate~\eqref{eq:joint posterior} with a variational posterior, which is then iteratively refined within a variational \ac{em} framework. Finally, a practical strategy is introduced for algorithm initialization. 

\subsection{Mean-field Variational Bayesian Inference}
A structured mean-field approach is considered to approximate the posterior inference based on~\eqref{eq:joint posterior}. Specifically, $p\!\left(
\boldsymbol{\Theta},
\boldsymbol{A},
\boldsymbol{\Gamma},
\boldsymbol{X}^{c},
\boldsymbol{\lambda}
\mid
\boldsymbol{Y}
\right)$ is approximated by a factorized variational posterior given by
\begin{equation}
\begin{split}
q(
\boldsymbol{\Theta},&
\boldsymbol{A},
\boldsymbol{\Gamma},
\boldsymbol{X}^{c}, \boldsymbol{\lambda}
)\\
&:=q\left(\boldsymbol{\Theta}\right)
q\left(\boldsymbol{A}\right)
q\left(\boldsymbol{\Gamma}\right)
q\left(\boldsymbol{X}^{c}\right)
q\left(\boldsymbol{\lambda}\right)
\\
&=
\left(
\prod_{m=1}^{M}
\prod_{\ell=1}^{L_m}
q\left(\boldsymbol{\theta}_{m,\ell}\right)
q\left(\boldsymbol{\alpha}_{m,\ell}\right)
q\left(\Gamma_{m,\ell}\right)
\right) 
\left(
\prod_{m=1}^{M} q\left(\lambda_{m}\right)
\right)
\\
&\quad\times
\left(
\prod_{k=1}^{K_0}
q\left(\boldsymbol{c}_{k}^{(0)}\right)
\right)
\left(
\prod_{m=1}^{M}
\prod_{k=1}^{K_m}
q\left(\widetilde{\boldsymbol{c}}_{k}^{(m)}\right)
\right).
\end{split}
\raisetag{20pt}
\label{eq:varitional pdf}
\end{equation}
To make $q:=q\left(
\boldsymbol{\Theta},
\boldsymbol{A},
\boldsymbol{\Gamma},
\boldsymbol{X}^{c},
\boldsymbol{\lambda}
\right)$ closely approximate $p:=p\!\left(
\boldsymbol{\Theta},
\boldsymbol{A},
\boldsymbol{\Gamma},
\boldsymbol{X}^{c},
\boldsymbol{\lambda}
\mid
\boldsymbol{Y}
\right)$, the former is optimized as a minimizer of the variational free energy $\mathcal{F}\left(q||p\right)$. This is formally equivalent to maximizing the \ac{elbo} $\zeta(q)$ based on the \ac{kl} divergence $D_{\text{KL}}\left(q||p\right)$~\cite{beal2003variational}, namely,
\begin{equation}
\begin{split}
    q^{*} &= \arg \max_{q} \zeta(q)\\
&=\arg \max_{q} \ln p(\boldsymbol{Y}) - D_{\text{KL}}\left(q||p\right)\\
&=\arg \max_{q} \mathbb{E}_{q} [ \ln p\left(
\boldsymbol{Y},
\boldsymbol{\Theta},
\boldsymbol{A},
\boldsymbol{\Gamma},
\boldsymbol{X}^{c},
\boldsymbol{\lambda}
\right) ] \\ & \qquad \qquad \qquad -  \mathbb{E}_{q} [ \ln q\left(
\boldsymbol{\Theta},
\boldsymbol{A},
\boldsymbol{\Gamma},
\boldsymbol{X}^{c},
\boldsymbol{\lambda}
\right) ],
\end{split}
\label{eq: max elbo}
\end{equation}
where $\mathbb{E}_{q}[\cdot]$ denotes the expectation with respect to $q$ over all variables.
The unconstrained optimal solution of~\eqref{eq: max elbo} for each factor is equal to~\cite{shutin2011sparse}
\begin{equation}
\ln q^{\star}(a)
=
\mathbb{E}_{q_{- a}}
\left[
\ln p\left(
\boldsymbol{Y},
\boldsymbol{\Theta},
\boldsymbol{A},
\boldsymbol{\Gamma},
\boldsymbol{X}^{c},
\boldsymbol{\lambda}
\right)
\right]
+
\mathrm{const,}
\label{eq: unconstrained solutions}
\end{equation}
where $a\in \{\boldsymbol{\theta}_{m,\ell},\boldsymbol{\alpha}_{m,\ell},\Gamma_{m,\ell},\boldsymbol{c}_{k}^{(0)},\widetilde{\boldsymbol{c}}_{k}^{(m)},\lambda_m\}$, and $\mathbb{E}_{q_{- a}}[\cdot]$ denotes the expectation with respect to $q$ over all parameters except~$a$.
Clearly, the unconstrained solution in~\eqref{eq: unconstrained solutions} is preferred. However, to obtain tractable variational factors, the candidate $q(a)$ would generally be constrained to a suitable parametric family $\mathcal{Q}_a$ according to the statistical properties of the corresponding variables. In this work, they are selected as follows.
\subsubsection{$q(\boldsymbol{\alpha}_{m,\ell})$} The amplitudes $\boldsymbol{\alpha}_{m,\ell}$ are assigned complex Gaussian variational distributions, consistent with the Gaussian prior and the linear-Gaussian structure of the observation model, namely
\begin{equation}
    q(\boldsymbol{\alpha}_{m,\ell})=\mathcal{CN}(\boldsymbol{\alpha}_{m,\ell};\boldsymbol{\mu}_{m,\ell}^{\boldsymbol{\alpha}},\boldsymbol{\Sigma}_{m,\ell}^{\boldsymbol{\alpha}}),
    \label{eq: q_alpha_complexNormal}
\end{equation}
where $\boldsymbol{\mu}_{m,\ell}^{\boldsymbol{\alpha}}$ and $\boldsymbol{\Sigma}_{m,\ell}^{\boldsymbol{\alpha}}$ denote the corresponding variational posterior mean and covariance matrix.

\subsubsection{$q(\Gamma_{m,\ell})$} Since the path-to-cluster association variable $\Gamma_{m,\ell}$ is discrete and $\Gamma_{m,\ell}\in \mathcal{C}^{(0)} \cup \mathcal{C}^{(m)} $, a categorical variational distribution is chosen as 
\begin{equation}
    q(\Gamma_{m,\ell}) = \text{Cat}(\Gamma_{m,\ell};\boldsymbol{\rho}_{m,\ell}),
    \label{eq:q_gamma}
\end{equation}
where 
$    \boldsymbol{\rho}_{m,\ell} = [{\rho}_{m,\ell}^{(0,1)},...,{\rho}_{m,\ell}^{(0,K_0)},{\rho}_{m,\ell}^{(m,1)},...,{\rho}_{m,\ell}^{(m,K_m)}]\transform$
collects the posterior association probabilities and satisfies
$    \sum_{k=1}^{K_0} {\rho}_{m,\ell}^{(0,k)} + \sum_{k'=1}^{K_m} {\rho}_{m,\ell}^{(m,k')}=1$.
\subsubsection{$q(\boldsymbol{\theta}_{m,\ell})$} Given the cluster-conditioned Gaussian prior in~\eqref{eq: prior_theta}, the unconstrained variational factor $\tilde{q}(\boldsymbol{\theta}_{m,\ell})$ generally does not retain a Gaussian form, since the channel model in~\eqref{eq:channel model1} depends highly nonlinearly on $\boldsymbol{\theta}_{m,\ell}$ through $\boldsymbol{B}(\boldsymbol{\theta}_{m,\ell})$. Nevertheless, for computational tractability and a compact characterization of the posterior uncertainty, we restrict $q(\boldsymbol{\theta}_{m,\ell})$ to the Gaussian family, i.e.,
\begin{equation}
    q(\boldsymbol{\theta}_{m,\ell}) = \mathcal{N}(\boldsymbol{\theta}_{m,\ell};\boldsymbol{\mu}_{m,\ell}^{\boldsymbol{\theta}},\boldsymbol{\Sigma}_{m,\ell}^{\boldsymbol{\theta}}).
    \label{eq:q_theta}
\end{equation}
The derivations of $\boldsymbol{\mu}_{m,\ell}^{\boldsymbol{\theta}}$ and $\boldsymbol{\Sigma}_{m,\ell}^{\boldsymbol{\theta}}$ will be introduced in the next subsection.
\subsubsection{$q(\boldsymbol{c}^{(0)}_{k})$ and $q(\widetilde{\boldsymbol{c}}^{(m)}_{k})$} To reduce complexity, we seek point estimates of the cluster states rather than maintaining their full posterior uncertainty\footnote{Considering more sophisticated forms of $q(\boldsymbol{c}^{(0)}_{k})$ and $q(\widetilde{\boldsymbol{c}}^{(m)}_{k})$ would require specifying the corresponding prior distributions. Since no prior knowledge of the clusters is assumed here, a detailed investigation of such extensions is beyond the scope of this paper.}. Accordingly, we restrict the corresponding variational factors to the family of Dirac measures, namely,
\begin{equation}
    q(\boldsymbol{c}^{(0)}_{k}) = \delta (\boldsymbol{c}^{(0)}_{k} - \hat{\boldsymbol{c}}^{(0)}_{k}),
    \label{eq:q_cluster1}
\end{equation}
\begin{equation}
    q(\widetilde{\boldsymbol{c}}^{(m)}_{k}) = \delta (\widetilde{\boldsymbol{c}}^{(m)}_{k} - \hat{\widetilde{\boldsymbol{c}}}^{(m)}_{k}).
    \label{eq:q_cluster2}
\end{equation}
\subsubsection{$q(\lambda_m)$}
Following~\cite{shutin2011sparse}, the variational factor $q(\lambda_m)$ is chosen as a Gamma distribution due to the conjugacy between the Gamma prior in~\eqref{eq:prior_noise} and the Gaussian likelihood with respect to the noise precision~$\lambda_m$. Specifically,
\begin{equation}
    q(\lambda_m)=\text{Gamma}(\lambda_m; a_{m}^{q},b_{m}^q),
\end{equation}
where $a_{m}^{q}$ and $b_{m}^q$ denote the shape and rate parameters of the variational posterior, respectively.

\subsection{Variational \ac{em} framework  }
\begin{figure}[t!]
     \centering
     {\includegraphics[width=0.50\textwidth]{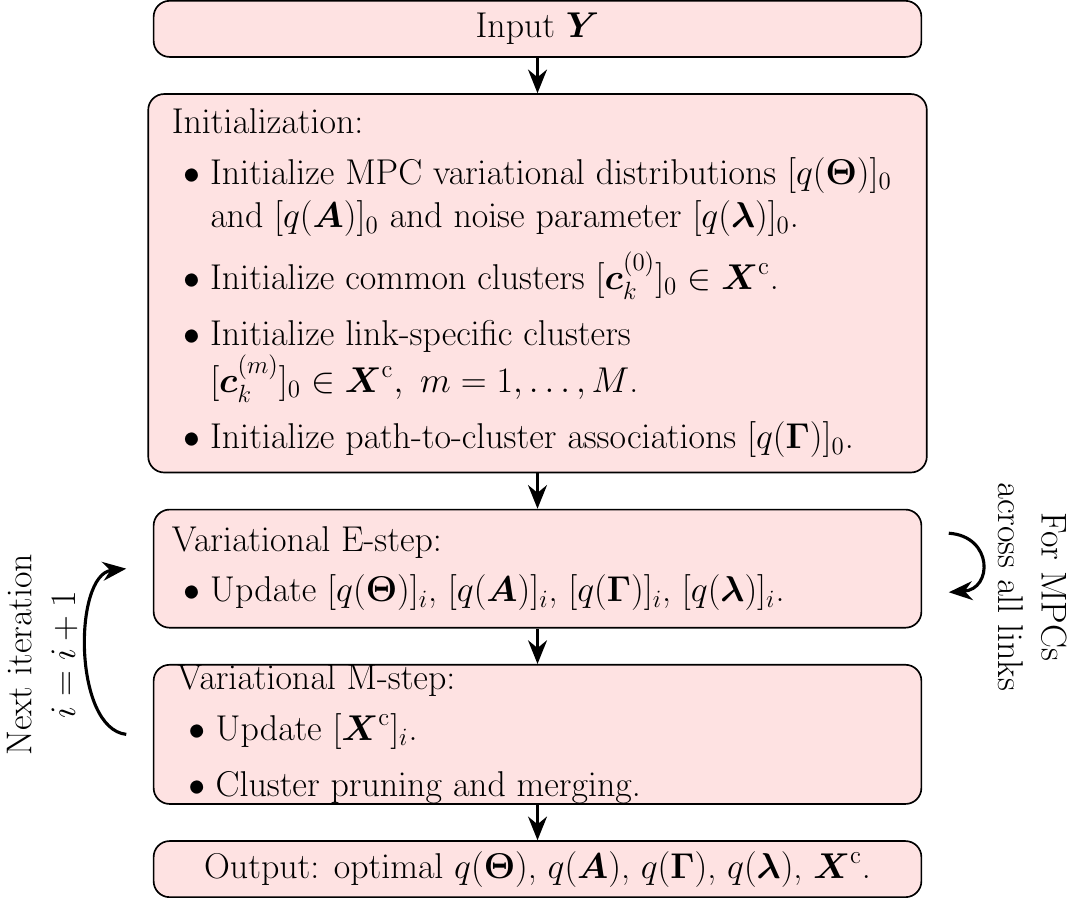}}
     \caption{A high-level overview of the proposed algorithm.}
     \label{fig:flowchart}
\end{figure}

Based on the hierarchical Bayesian network illustrated in Fig.~\ref{fig:Bayesian_network}, and noting from~\eqref{eq:q_cluster1} and~\eqref{eq:q_cluster2} that the inference of the cluster states $\boldsymbol{X}^{\text{c}}$ reduces to point estimation, the entire inference problem is formally equivalent to one in which $ \{\boldsymbol{\Theta},\boldsymbol{A},\boldsymbol{\Gamma},\boldsymbol{\lambda}\}$ are treated as stochastic latent variables, while $\boldsymbol{X}^{c}$ is treated as an unknown deterministic parameter. For notational simplicity, let $\boldsymbol{Z}:= \{\boldsymbol{\Theta},\boldsymbol{A},\boldsymbol{\Gamma},\boldsymbol{\lambda}\}$. Consequently, the variational optimization in~\eqref{eq: max elbo} can be reformulated as follows:
\begin{equation}
\begin{aligned}
\left\{
q(\boldsymbol Z),
\boldsymbol X^{\mathrm c}
\right\}
&=
\arg\max_{\substack{
q(\boldsymbol Z),
\boldsymbol X^{\mathrm c}
}}
\zeta\!\left(
q(\boldsymbol Z),
\boldsymbol X^{\mathrm c}
\right)\\
&= \arg\max_{\substack{
q(\boldsymbol Z),
\boldsymbol X^{\mathrm c}
}} \mathbb E_{q(\boldsymbol Z)}
\left[
\ln
p\!\left(
\boldsymbol Y,
\boldsymbol Z,
\boldsymbol X^{\mathrm c}
\right)
\right]
\\
&\quad-
\mathbb E_{q(\boldsymbol Z)}
\left[
\ln q(\boldsymbol Z)
\right].
\end{aligned}
\label{eq:vem_opt}
\end{equation}
This optimization can be solved through a variational \ac{em} strategy, in which $q(\boldsymbol{Z})$ and $\boldsymbol{X}^{\text{c}}$ are updated iteratively by holding the other fixed during the E-step and M-step, respectively. Specifically, 
\begin{equation}
\text{Variational E-step:}\quad [q(\boldsymbol Z)]_{i+1}
=
\underset{q(\boldsymbol{Z})}{\arg\max}\;
\zeta\!\left(
q(\boldsymbol Z),
[{\boldsymbol X}^{\mathrm c} ]_i
\right),
\label{eq:vem_estep}
\end{equation}
\begin{equation}
\text{Variational M-step:} \quad
[{\boldsymbol X}^{\mathrm c}]_{i+1}
=
\underset{\boldsymbol{X}^{\mathrm{c}}}{\arg\max}\;
\zeta\!\left(
[q(\boldsymbol Z)]_{i+1},
\boldsymbol X^{\mathrm c}
\right),
\label{eq:vem_mstep}
\end{equation}
where $[\cdot]_{i}$ denotes the estimates after the $i$-th iteration. A high-level overview of the \ac{em} framework is illustrated in Fig.~\ref{fig:flowchart}, while the details of each step are introduced as follows.
\subsubsection{Variational E-step}
To solve~\eqref{eq:vem_estep}, we adopt the \ac{cavi} principle, whereby each individual factor $q(a), a\in\{\boldsymbol{\theta}_{m,\ell},\boldsymbol{\alpha}_{m,\ell},\Gamma_{m,\ell},\lambda_m\}$ is sequentially updated while holding the remaining factors fixed. Since each variational factor is fully characterized by its variational parameters, updating $q(a)$ is equivalent to updating the corresponding variational parameters. 
The resulting coordinate updates are derived below. For notational simplicity, we omit the iteration index $i$ in the following derivations and assume that each factor is updated using the most recently available estimates of all remaining variational factors. Due to space limitations, detailed derivations of the following E-step updates are provided in Supplementary Material~\cite{ThisPaperSupplementary},~Sec.~S-I.
\begin{itemize}
    \item $q(\boldsymbol{\alpha}_{m,\ell})$:
The corresponding variational parameters $\boldsymbol{\mu}_{m,\ell}^{\boldsymbol{\alpha}}$ and $\boldsymbol{\Sigma}_{m,\ell}^{\boldsymbol{\alpha}}$ in~\eqref{eq: q_alpha_complexNormal} admit the following closed-form updates:
\begin{equation}
\boldsymbol{\Sigma}_{m,\ell}^{\alpha}
=
\left(
[\boldsymbol{q}_{m,\ell}^{\boldsymbol{\alpha}}]^{-1}
+ \bar{\lambda}_m
\mathbb{E}_{q(\boldsymbol{\theta}_{m,\ell})}
\left[
\boldsymbol{B}^{\hermitian}(\boldsymbol{\theta}_{m,\ell})
\boldsymbol{B}(\boldsymbol{\theta}_{m,\ell})
\right]
\right)^{-1},
\label{eq: q_alpha gamma}
\end{equation}
\begin{equation}
\boldsymbol{\mu}_{m,\ell}^{\alpha}
=
\bar{\lambda}_m
\boldsymbol{\Sigma}_{m,\ell}^{\alpha}
\overline{\boldsymbol{B}}_{m,\ell}^{H}
\boldsymbol{r}_{m,\ell},
\end{equation}
where $\bar{\lambda}_m:=\mathbb{E}_{q(\lambda_m)}[\lambda_m]=a_{m}^{q}\big/b_{m}^q$,
$\boldsymbol{r}_{m,\ell}
:=
\boldsymbol{y}_{m}
-
\sum_{\ell'\neq \ell}
\overline{\boldsymbol{B}}_{m,\ell'}
\boldsymbol{\mu}_{m,\ell'}^{\alpha}$ denoting the variational residual, and
\begin{equation}
\overline{\boldsymbol{B}}_{m,\ell}
:=
\mathbb{E}_{q(\boldsymbol{\theta}_{m,\ell})}
\left[
\boldsymbol{B}(\boldsymbol{\theta}_{m,\ell})
\right].
\end{equation}
\item $q(\Gamma_{m,\ell})$: The variational parameters in~\eqref{eq:q_gamma} also admit closed-form updates. Specifically,
\begin{equation}
    \rho_{m,\ell}^{(0/m,k)} = \frac{r_{m,\ell}^{(0/m,k)}\exp\left\{ \eta_{m,\ell}(\boldsymbol{c}_{k}^{(0/m)}) \right\}}{\mathcal{Z}_{m,\ell}} ,
\label{eq:update rho}
\end{equation}
where the normalization factor is given by
\begin{equation}
\begin{split}
        \mathcal{Z}_{m,\ell} = \sum_{k=1}^{K_0} r_{m,\ell}^{(0,k)}&\exp\left\{ \eta_{m,\ell}(\boldsymbol{c}_{k}^{(0)}) \right\} \\
        &+ \sum_{k'=1}^{K_m} r_{m,\ell}^{(m,k')}\exp\left\{ \eta_{m,\ell}(\widetilde{\boldsymbol{c}}_{k'}^{(m)}) \right\},
\end{split}
    \label{eq:normalization factor}
\end{equation}
and 
\begin{equation}
\begin{split}
\eta&_{m,\ell}\!\left(c_k^{(0/m)}\right)\\
&= -\frac{1}{2}\Bigl[
    d\log(2\pi)
    + \log\det\!\left(\tilde{\boldsymbol{q}}_{m,k}^{(0/m)}\right) \\
&\quad+ \operatorname{tr}\!\left[
    \left(\tilde{\boldsymbol{q}}_{m,k}^{(0/m)}\right)^{-1}
    \boldsymbol{\Sigma}_{m,\ell}^{\theta}
    \right] \\
&\quad+ \left(\boldsymbol{\mu}_{m,\ell}^{\theta}
         - \tilde{\boldsymbol{\kappa}}_{m,k}^{(0/m)}\right)^{\mathsf T}
   \left(\tilde{\boldsymbol{q}}_{m,k}^{(0/m)}\right)^{-1}
   \left(\boldsymbol{\mu}_{m,\ell}^{\theta}
         - \tilde{\boldsymbol{\kappa}}_{m,k}^{(0/m)}\right)
\Bigr],
\end{split}
\raisetag{50pt}
\label{eq: eta}
\end{equation}
is interpreted as the association weight when $\Gamma_{m,\ell}=c_k^{(0/m)}$ and $d=\dim (\boldsymbol{\theta}_{m,\ell})$.
\item $q(\boldsymbol{\theta}_{m,\ell})$:  The (unconstrained) optimal $\tilde{q}(\boldsymbol{\theta}_{m,\ell})$ of~\eqref{eq:vem_estep} is given by
\begin{equation}
\begin{aligned}
\ln \tilde{q}\left(\boldsymbol{\theta}_{m,\ell}\right)
=
\mathbb{E}_{q_{-\boldsymbol{\theta}_{m,\ell}}}
\Big[
&\ln p\left(
\boldsymbol{y}_m
\mid
\boldsymbol{\theta}_{m,1:L_m},
\boldsymbol{\alpha}_{m,1:L_m},
\lambda_m
\right)
\\
&+
\ln p\left(
\boldsymbol{\theta}_{m,\ell}
\mid
\Gamma_{m,\ell},
\boldsymbol{X}^{\mathrm{c}}
\right)
\Big]
+\mathrm{const},
\end{aligned}
\label{eq: q_theta_ml}
\end{equation}
which generally does not yield a Gaussian-form variational factor. In this case, the approximate solution of a Gaussian $q(\boldsymbol{\theta}_{m,\ell})=\mathcal{N}(\boldsymbol{\theta}_{m,\ell};\boldsymbol{\mu}_{m,\ell}^{\boldsymbol{\theta}},\boldsymbol{\Sigma}_{m,\ell}^{\boldsymbol{\theta}})$ is obtained by further solving  
\begin{equation}
\begin{split}
q(\boldsymbol{\theta}_{m,\ell})=\underset{{q(\boldsymbol{\theta}_{m,\ell}) \in \mathcal{Q}_{\boldsymbol{\theta}}}}{\arg \min} D_{\text{KL}}\left(q(\boldsymbol{\theta}_{m,\ell})||\tilde{q}(\boldsymbol{\theta}_{m,\ell})\right).
\end{split}
\raisetag{20pt}
\label{eq: q_theta2}
\end{equation}
The closed-form updates of $\boldsymbol{\mu}_{m,\ell}^{\boldsymbol{\theta}}$ and $\boldsymbol{\Sigma}_{m,\ell}^{\boldsymbol{\theta}}$ through~\eqref{eq: q_theta2} are generally unavailable. In this work, we employ a variational Laplace approximation \cite{ThisPaperSupplementary} to solve \eqref{eq: q_theta2}.
\item $q(\lambda_m)$: The optimal variational parameters $a_m^q$ and $b_m^q$ are given by
\begin{equation}
    a_m^q = a_m^\lambda + d_{\boldsymbol{y}_m},
\end{equation}
\begin{equation}
    b_m^q = b_m^{\lambda} + \epsilon_m,
\end{equation}
where $d_{\boldsymbol{y}_m}=\dim (\boldsymbol{y}_m)$, and 
\begin{equation}
    \epsilon_m := \mathbb{E}_{q(\boldsymbol{\theta},\boldsymbol{\alpha})} \left[  \| \boldsymbol{y}_m- \sum_{\ell=1}^{\mathcal{L}_m}\boldsymbol{B}(\boldsymbol{\theta}_{m,\ell})\boldsymbol{\alpha}_{m,\ell} \|_{\text{F}}^2\right]
\end{equation}
denotes the variational expected residual energy. 
\end{itemize}
\subsubsection{Variational M-step}
We assume a non-informative prior on \(\boldsymbol{X}^{\text{c}}\), under which the M-step optimization in~\eqref{eq:vem_mstep} further reduces to
\begin{equation}
\begin{aligned}
\boldsymbol{X}^{\mathrm{c}}
&=
\underset{\boldsymbol{X}^{\mathrm{c}}}{\arg\max}\;
\mathbb{E}_{q(\boldsymbol{\Theta})q(\boldsymbol{\Gamma})}
\left[
\ln p\left(
\boldsymbol{\Theta}
\mid
\boldsymbol{\Gamma},
\boldsymbol{X}^{\mathrm{c}}
\right)
\right]\\
&= \underset{\boldsymbol{X}^{\mathrm{c}}}{\arg\max}
\sum_{m=1,\ell=1}^{M,\mathcal{L}_m}
\Big[
\sum_{k=1}^{K_0}
\rho_{m,\ell}^{(0,k)}
\eta_{m,\ell}\left(\boldsymbol{c}_k^{(0)}\right)\\
&\hspace{10em}+
\sum_{k=1}^{K_m}
\rho_{m,\ell}^{(m,k)}
\eta_{m,\ell}\left(\widetilde{\boldsymbol{c}}_k^{(m)}\right)
\Big].
\end{aligned}
\label{eq:Mstep2}
\end{equation}
It can be observed that the objective function in~\eqref{eq:Mstep2} is separable with respect to the individual cluster states, allowing them to be optimized independently. Specifically, for the link-specific clusters associated with the AP-$m$ link,
\begin{equation}
\begin{aligned}
\widetilde{\boldsymbol{c}}^{(m)}_{k}
= \underset{\widetilde{\boldsymbol{c}}^{(m)}_{k}}{\arg\max}
\sum_{\ell=1}^{L_m}
\rho_{m,\ell}^{(m,k)}
\eta_{m,\ell}\left(\widetilde{\boldsymbol{c}}_k^{(m)}\right) ,
\end{aligned}
\label{eq:Mstep3-1}
\end{equation}
where $m=1,...,M$, $k=1,...,K_m$, and $\eta_{m,\ell}\left(\cdot\right)$ is defined in~\eqref{eq: eta}. The optimization admits closed-form solutions as 
\begin{equation}
{\widetilde{\boldsymbol{\kappa}}}_{k}^{(m)}
=
\displaystyle
\sum_{\ell=1}^{L_m}
\rho_{m,\ell}^{(m,k)}
\boldsymbol{\mu}_{m,\ell}^{\theta}
\Big/\displaystyle
\sum_{\ell=1}^{L_m}
\rho_{m,\ell}^{(m,k)},
\label{eq:34}
\end{equation}
\begin{equation}
{\widetilde{\boldsymbol{q}}}_{k}^{(m)}
=\displaystyle
\sum_{\ell=1}^{L_m}
\rho_{m,\ell}^{(m,k)}
\left[
\boldsymbol{\Sigma}_{m,\ell}^{\theta}
+
\boldsymbol{\delta}_{m,\ell,k}
\boldsymbol{\delta}_{m,\ell,k}\transform
\right]
\Big/
\displaystyle
\sum_{\ell=1}^{L_m}
\rho_{m,\ell}^{(m,k)},
\label{eq:35}
\end{equation}
where $\boldsymbol{\delta}_{m,\ell,k}
:=\boldsymbol{\mu}_{m,\ell}^{\theta}-{\widetilde{\boldsymbol{\kappa}}}_{k}^{(m)}.$ For the common clusters,
\begin{equation}
\begin{aligned}
\boldsymbol{c}^{(0)}_{k}
= \underset{\boldsymbol{c}^{(0)}_{k}}{\arg\max}
\sum_{m=1}^{M}\sum_{\ell=1}^{L_m}
\rho_{m,\ell}^{(0,k)}
\eta_{m,\ell}\left(\boldsymbol{c}_k^{(0)}\right),
\end{aligned}
\label{eq:Mstep3-2}
\end{equation}
where $k=1,...,K_0$. However, a closed-form solution to~\eqref{eq:Mstep3-2} is generally unavailable since the corresponding local-domain $\widetilde{\boldsymbol{\kappa}}^{(0)}_{m,k}$ and $\widetilde{\boldsymbol{q}}^{(0)}_{m,k}$ in $\eta_{m,\ell}\left(\boldsymbol{c}_k^{(0)}\right)$ depend nonlinearly on the global-domain state~$\boldsymbol{c}^{(0)}_k$ through the mappings $\mathcal{G}_{\boldsymbol{\kappa}}(\cdot)$ and $\mathcal{G}_{\boldsymbol{q}}(\cdot)$, as described in Appendix~\ref{appendix:definition of the mapping relations}. Therefore, in this work, the optimal solution to~\eqref{eq:Mstep3-2} is obtained via numerical optimization.

During the iterations, the numbers of retained MPCs and clusters are adaptively adjusted to maintain a tractable model order. Specifically, the number of \acp{mpc} in each link is determined using the widely adopted \ac{bic}~\cite{stoica2004model}, while the number of clusters is controlled through a cluster-pruning step that discards clusters containing an insufficient number of \acp{mpc}.
The expected number of \acp{mpc} associated with a cluster is probabilistically quantified as
$\mathcal{D}(c_{k})=\sum_{m=1}^{M}\sum_{\ell=1}^{\mathcal{L}_m}q(\Gamma_{m,\ell}= c_{k})$,
where $\mathcal{L}_m$ denotes the total number of \acp{mpc} in the $m$-th AP--UE link. A cluster is retained for subsequent \ac{em} iterations only if $\mathcal{D}(c_{k})$ exceeds a predefined threshold $\delta_{\mathcal{D}}$. Otherwise, the cluster is pruned and removed from the candidate set for the next E-step\footnote{All MPCs remain in the channel model after cluster pruning. In the next E-step, their association probabilities are recomputed using~\eqref{eq:update rho} and normalized over the remaining candidate clusters for each AP–UE link. The pruning step retains at least one candidate with positive prior probability for each link.}. A common cluster $c_k^{(0)}$ is retained only if $\mathcal{D}_m(c_k^{(0)})$ exceeds $\delta_{\mathcal{D}}$ in at least two links. Otherwise, it degenerates into a link-specific cluster. In addition, clusters with sufficiently close centers are merged, i.e., $|\boldsymbol{\kappa}_{k'}-\boldsymbol{\kappa}_{k}|<\boldsymbol{\delta}_{\kappa}$, where $|\cdot|$ and $<$ denote the element-wise absolute value and comparison, respectively, and $\boldsymbol{\delta}_{\kappa}$ is a predefined threshold\footnote{Existing model-order determination strategies could also be employed to estimate the number of potential clusters. For example, inspired by multipath sparsity as reported in~\cite{shutin2011sparse}, the sparsity of propagation clusters in the physical environment could be exploited for automatic model-order determination. A detailed investigation of such strategies is left for future work.}.

\subsection{Practical Initialization Strategy}
The initial $q(\boldsymbol{\Theta})$, $q(\boldsymbol{A})$, $q(\boldsymbol{\Gamma})$, $q(\boldsymbol{\lambda})$ and $\boldsymbol{X}^{\text{c}}$ need to be determined before the first variational \ac{em} iteration. Proper initialization is critical to the overall inference procedure, particularly when local optimization methods, such as Newton or quasi-Newton methods, are employed to solve the numerical optimization problems in~\eqref{eq: q_theta2} and~\eqref{eq:Mstep3-2}. 
We sequentially initialize the variational factors and cluster states as follows.
Here, $[a]_0$ denotes the initial guess of $a$.

\subsubsection{$[q(\boldsymbol{\Theta})]_0$, $[q(\boldsymbol{A})]_0$, and $[q(\boldsymbol{\lambda})]_0$} Since no clusters have been initialized at this stage, we temporarily omit the cluster-conditioned prior~\eqref{eq: prior_theta} for each $\boldsymbol{\theta}\in \boldsymbol{\Theta} $ and the Gaussian prior~\eqref{eq: prior_alpha} for each $\boldsymbol{\alpha} \in \boldsymbol{A}$, thereby ignoring the intra- and inter-link cluster dependencies among the paths. Given the observation $\boldsymbol{Y}$, the initialization of $\boldsymbol{\Theta}$ and $\boldsymbol{A}$ thus reduces to a \ac{ml}-based estimation, formulated as $\underset{\boldsymbol{\Theta},\boldsymbol{A}}{\arg\max} \; p(\boldsymbol{Y}|\boldsymbol{\Theta},\boldsymbol{A})$, which can be solved independently for each AP~$m$--UE link. Following existing \ac{ml}-based methods, such as \ac{sage}~\cite{fleury1999channel}, we adopt a \ac{sic} principle, under which the observation used to initialize path $\ell$ is given by
\begin{equation}
    [\boldsymbol{y}_{m,\ell}]_0=\boldsymbol{y}_m - \sum_{\ell'=1}^{\ell-1}\boldsymbol{B}\left([\boldsymbol{\mu}_{m,\ell'}^{\boldsymbol{\theta}}]_{0}\right)[\boldsymbol{\mu}_{m,\ell'}^{\boldsymbol{\alpha}}]_0.
\end{equation}
Then the initialized means $[\boldsymbol{\mu}_{m,\ell}^{\boldsymbol{\theta}}]_{0}$ of $[q(\boldsymbol{\theta}_{m,\ell})]_0$ and $[\boldsymbol{\mu}_{m,\ell}^{\boldsymbol{\alpha}}]_0$ of $[q(\boldsymbol{\alpha}_{m,\ell})]_0$ are expressed as
\begin{equation}
    [\boldsymbol{\mu}_{m,\ell}^{\boldsymbol{\theta}}]_0 = \underset{\boldsymbol{\mu}_{m,\ell}^{\boldsymbol{\theta}}}{\arg \max} \;\Lambda(\boldsymbol{\mu}_{m,\ell}^{\boldsymbol{\theta}};[\boldsymbol{y}_{m,\ell}]_0),
    \label{eq: mu_theta_0}
\end{equation}
\begin{equation}
\begin{split}
       [\boldsymbol{\mu}_{m,\ell}^{\boldsymbol{\alpha}}]_0 = \big[\boldsymbol{B}\left([\boldsymbol{\mu}_{m,\ell}^{\boldsymbol{\theta}}]_0\right)\hermitian&\boldsymbol{B}\left([\boldsymbol{\mu}_{m,\ell}^{\boldsymbol{\theta}}]_0\right)\big]^{-1}\\ &\cdot\boldsymbol{B}\left([\boldsymbol{\mu}_{m,\ell}^{\boldsymbol{\theta}}]_0\right)\hermitian[\boldsymbol{y}_{m,\ell}]_0, 
\end{split}
\raisetag{30pt}
\end{equation}
where $\Lambda(\boldsymbol{\mu}_{m,\ell}^{\boldsymbol{\theta}};[\boldsymbol{y}_{m,\ell}]_0)$ is obtained by inserting the best linear unbiased estimator of $[\boldsymbol{\mu}_{m,\ell}^{\boldsymbol{\alpha}}]_0$ back into the likelihood $p([\boldsymbol{y}_{m,\ell}]_0|\boldsymbol{\mu}_{m,\ell}^{\boldsymbol{\theta}},\boldsymbol{\alpha}_{m,\ell})$. The corresponding covariance $[\boldsymbol{\Sigma}_{m,\ell}^{\boldsymbol{\theta}}]_0$ is initialized using the inverse Hessian evaluated at the estimate obtained from~\eqref{eq: mu_theta_0}. 

After $[\boldsymbol{\mu}_{m,\ell}^{\boldsymbol{\theta}}]_0$ and $[\boldsymbol{\mu}_{m,\ell}^{\boldsymbol{\alpha}}]_0$ have been initialized for all paths, define the initialized residual as 
\begin{equation}
    [\boldsymbol{r}_m]_0=\boldsymbol{y}_m - \sum_{\ell}^{\mathcal{L}_m}\boldsymbol{B}\left([\boldsymbol{\mu}_{m,\ell}^{\boldsymbol{\theta}}]_{0}\right)[\boldsymbol{\mu}_{m,\ell}^{\boldsymbol{\alpha}}]_0.
    \label{eq:40}
\end{equation}
The variational parameters of $[q(\lambda_m)]_{0}$ are then initialized as
\begin{equation}
    [a_m^{q}]_0=a_{m}^{\lambda} + d_{\boldsymbol{y}_m},
\end{equation}
\begin{equation}
    [b_m^q]_0 
    \approx b_m^{\lambda} +  \|  [\boldsymbol{r}_m]_0 \|_{\text{F}}^2 .
\end{equation}
Finally, the initial $[\boldsymbol{\Sigma}_{m,\ell}^{\boldsymbol{\alpha}}]_0$ is obtained from \eqref{eq: q_alpha gamma} using $[q(\boldsymbol{\theta}_{m,\ell})]_0$ and $[q(\lambda_m)]_0$.
\subsubsection{$[\boldsymbol{X}^{\text{c}}]_0$ and $[q(\boldsymbol{\Gamma})]_0$} Directly initializing all clusters jointly is challenging because the states to be estimated for the common and link-specific clusters reside in different parameter domains. To address this issue, we adopt a two-stage strategy that initializes common clusters first, followed by link-specific clusters. 
For clarity, let $\mathcal{C}_{\text{D}} \subseteq \mathcal{C}^{(0)}$ denote the set of common clusters whose states have already been initialized, and let $\mathcal{C}_{\text{U}}=\mathcal{C}^{(0)} \mathbin{\backslash}  \mathcal{C}_{\text{D}}$ denote the set of remaining uninitialized common clusters. 
Here, $K_0$ and $K_m$ are the numbers of candidate common and link-specific clusters to be initialized, respectively, which are pre-specified and subsequently reduced by the cluster-pruning step.

We first recall that the path parameter $\boldsymbol{\theta}_{m,\ell}$ of an \ac{mpc} originating from a common cluster $c_k \in \mathcal{C}^{(0)}$ can be characterized based on the corresponding cluster center $\boldsymbol{\kappa}_k^{(0)}$, which follows
\begin{equation}
    \boldsymbol{\theta}_{m,\ell} = \mathcal{G}_{\boldsymbol{\kappa}}(\boldsymbol{\kappa}_k^{(0)},\boldsymbol{x}_{m}^{\text{ap}})+\Delta \boldsymbol{\theta}_{m,\ell},
    \label{eq: relation_cluster_center_to_mpc}
\end{equation}
where, as defined in Section~II-B, $\mathcal{G}_{\boldsymbol{\kappa}}(\cdot)$ maps the global-domain cluster center to the delay-angle domain, while $\Delta \boldsymbol{\theta}_{m,\ell}$ denotes the parameter offset of the path relative to the corresponding cluster center. Based on this representation, we further reformulate the channel model in~\eqref{eq:channel model1} with the clusters as
\begin{equation}
\begin{split}
       \boldsymbol{y}_{m} = & \underbrace{\sum_{c_k\in \mathcal{C}^{(0)}} \sum_{\ell \in c_k} \boldsymbol{B}\big(\mathcal{G}_{\boldsymbol{\kappa}}(\boldsymbol{\kappa}^{(0)}_{k},\boldsymbol{x}_{m}^{\text{ap}})+\Delta \boldsymbol{\theta}_{m,\ell}\big)\boldsymbol{\alpha}_{m,\ell}}_{\text{Paths from common clusters}} \\
        &\qquad \qquad \qquad+ \underbrace{\sum_{c_{k'}\in \mathcal{C}^{(m)}} \sum_{\ell \in c_{k'}} \boldsymbol{B}\big(\boldsymbol{\theta}_{m,\ell}\big)\boldsymbol{\alpha}_{m,\ell}}_{\text{Paths from link-specific clusters}}+ \mathbf{w}_m,
\end{split}
\label{eq:channel model2}
\raisetag{20pt}
\end{equation}
which explicitly decomposes the channel into contributions from various clusters. Motivated by this representation and following the \ac{sic} principle, we initialize the common clusters as follows.

Specifically, a new common cluster is detected from the residual observations across all AP--UE links. Let $\boldsymbol{y}_{m}^{\text{re}}$ denote the residual observation at AP~$m$, with $\boldsymbol{y}_{m}^{\text{re}}=\boldsymbol{y}_{m}$ initially. From~\eqref{eq:channel model2}, the center of a common cluster is expected to simultaneously match the observations across multiple AP--UE links when mapped to their respective local delay-angle domains. Accordingly, it can be identified by non-coherently combining the matched-filter outputs obtained across these links\footnote{We consider a non-coherent combination here so that phase synchronization among the APs is not required.}. Specifically, the center of a newly detected common cluster $c_k^{(0)}$ is initialized according to
\begin{equation}
    [\boldsymbol{\kappa}_{k}^{(0)}]_{0}= \underset{\boldsymbol{\kappa}_{k}^{(0)}}{\arg \max} \sum_{m} \| \boldsymbol{B}^{\text{H}}\big(\mathcal{G}_{\boldsymbol{\kappa}}(\boldsymbol{\kappa}^{(0)}_{k},\boldsymbol{x}_{m}^{\text{ap}})\big) \boldsymbol{y}^{\text{re}}_m \|^2.
\label{eq: matched filter}
\end{equation}
The maximization in~\eqref{eq: matched filter} can be efficiently implemented using a coarse-to-fine grid search over the parameter domain. 
Once the center of a newly detected common cluster is initialized, the initial cluster spread is set to a predefined value $[\boldsymbol{q}^{(0)}_{k}]_0$, and the initialized-cluster set is updated as $\mathcal{C}_{\text{D}}\leftarrow\mathcal{C}_{\text{D}}\cup \{c_k^{(0)}\}$.

Each time a new common cluster is initialized, the path-to-cluster association variables $\Gamma_{m,\ell}$ for all $m=1,...,M$ and $\ell=1,...,\mathcal{L}_{m}$ are updated with respect to all currently initialized clusters. Specifically, the unnormalized weight for associating path $\ell$ with an initialized common cluster is given by
\begin{equation}
    \widetilde{\rho}_{m,\ell}^{(0,k)} = r_{m,\ell}^{(0,k)}\exp \{ \eta_{m,\ell}([\boldsymbol{c}_k^{(0)}]_0)\}, \quad k=1,...,|\mathcal{C}_{\text{D}}|,
\end{equation}
 and $\eta_{m,\ell}(\cdot)$ follows the definition of~\eqref{eq: eta}. For the case where path $\ell$ is not associated with any initialized common cluster, it may originate either from a common cluster in $\mathcal{C}_\text{U}$ that has not yet been initialized, or from one of the link-specific clusters in $\mathcal{C}^{(m)}$, none of which has been initialized at this stage. Marginalizing over these unresolved cluster states leads to an approximately flat Gaussian-mixture density over the considered MPC-parameter domain. We therefore represent all unresolved cluster hypotheses by a common uniform density over $\boldsymbol{\Omega}_m$, yielding $p(\boldsymbol{\theta}_{m,\ell}|\Gamma_{m,\ell}=c_k)=\mathcal{U}(\boldsymbol{\Omega}_m)$, $c_k\in \mathcal{C}_{\text{U}}\cup\mathcal{C}^{(m)}$, and the unnormalized weight for associating path $\ell$ with the unresolved hypotheses can be expressed as
\begin{equation}
    \widetilde{\rho}_{m,\ell}^{\text{U}}=\frac{1}{|\boldsymbol{\Omega}_m|}\Bigg(\sum_{c_k\in\mathcal{C}_{\text{U}}}r^{(0,k)}_{m,\ell}+\sum_{k'=1}^{K_m}r^{(m,k')}_{m,\ell}\Bigg),
    \label{eq: rho U}
\end{equation}
where $|\boldsymbol{\Omega}_m|$ denotes the measure of the considered parameter domain $\boldsymbol{\Omega}_m$. The path-to-cluster association probabilities are then obtained by normalization, i.e., $\rho_{m,\ell}^{(0,k)}=\widetilde{\rho}_{m,\ell}^{(0,k)}\big/\mathcal{Z}_{m,\ell}$ for $c_k\in\mathcal{C}_{\text{D}}$ and $\rho_{m,\ell}^{\text{U}}=\widetilde{\rho}_{m,\ell}^{\text{U}}\big/\mathcal{Z}_{m,\ell}$, where $\mathcal{Z}_{m,\ell}=\sum_{k=1}^{|\mathcal{C}_{\text{D}}|}\widetilde{\rho}_{m,\ell}^{(0,k)}+\widetilde{\rho}_{m,\ell}^{\text{U}}$. Since the second sum in~\eqref{eq: rho U} does not vanish as $\mathcal{C}_{\text{U}}$ shrinks, a path that is poorly explained by all initialized common clusters retains a non-negligible $\rho_{m,\ell}^{\text{U}}$ rather than being forced onto one of them.

After updating the association probabilities, the signal components from the currently initialized common clusters are probabilistically removed from the observations. Specifically, the variational residual observation used to initialize the next candidate common cluster is constructed as 
\begin{equation}
 \boldsymbol{y}_m^{\mathrm{re}}
=
\boldsymbol{y}_m
-
\sum_{c_k^{(0)} \in \mathcal{C}_{\text{D}}}
\sum_{\ell=1}^{\mathcal{L}_m}
\rho_{m,\ell}^{(0,k)}
\boldsymbol{B}\!\left(
    [\boldsymbol{\mu}_{m,\ell}^{\theta}]_0
\right)
[\boldsymbol{\mu}_{m,\ell}^{\alpha}]_0 .
    \label{eq: redisual observation}
\end{equation}
Since $\sum_{c_k\in\mathcal{C}_{\text{D}}}\rho_{m,\ell}^{(0,k)}+\rho_{m,\ell}^{\text{U}}=1$, \eqref{eq: redisual observation} can be equivalently written, using~\eqref{eq:40}, as
$ \boldsymbol{y}_m^{\mathrm{re}}
=
\sum_{\ell=1}^{\mathcal{L}_m}
\rho_{m,\ell}^{\text{U}}
\boldsymbol{B}\!\left(
    [\boldsymbol{\mu}_{m,\ell}^{\theta}]_0
\right)
[\boldsymbol{\mu}_{m,\ell}^{\alpha}]_0
+[\boldsymbol{r}_m]_0$,
i.e., the residual retains exactly the portion of each path that is not attributed to the initialized common clusters. The above procedures~\eqref{eq: matched filter}--\eqref{eq: redisual observation} are repeated until a sufficient number $K_0$ of common clusters have been detected, at which point $\mathcal{C}_{\text{U}}=\emptyset$ and $\rho_{m,\ell}^{\text{U}}$ reduces to the probability that path $\ell$ originates from a link-specific cluster of the $m$-th link. The link-specific clusters are then initialized independently for each AP--UE link from the components constituting $\boldsymbol{y}_m^{\text{re}}$. Specifically, the MPC estimates $[\boldsymbol{\mu}_{m,\ell}^{\theta}]_0$ are grouped into $K_m$ clusters in the local delay-angle domain using existing clustering methods, e.g.,~\cite{cai2020dynamic}, with $\rho_{m,\ell}^{\text{U}}$ serving as the weight of each MPC. Let $g_{m,\ell}^{(k)}\in\{0,1\}$ denote the resulting membership of path $\ell$ in the $k$-th link-specific cluster, and define $\beta_{m,\ell}^{(k)}=\rho_{m,\ell}^{\text{U}}\,g_{m,\ell}^{(k)}$. The initial local-domain center and spread of this cluster are then given by~\eqref{eq:34} and~\eqref{eq:35}, respectively, with $\rho_{m,\ell}^{(m,k)}$ replaced by $\beta_{m,\ell}^{(k)}$. After all clusters have been initialized, their states and the path-to-cluster associations are further refined according to~\eqref{eq:Mstep2} and~\eqref{eq:update rho}, respectively, yielding the initial $[\boldsymbol{X}^{\text{c}}]_0$ and $[q(\boldsymbol{\Gamma})]_0$ for the subsequent variational EM iterations.

\section{Performance Evaluation}
\begin{figure}[tb!]
 \centering
    {\includegraphics[width=0.45\textwidth]{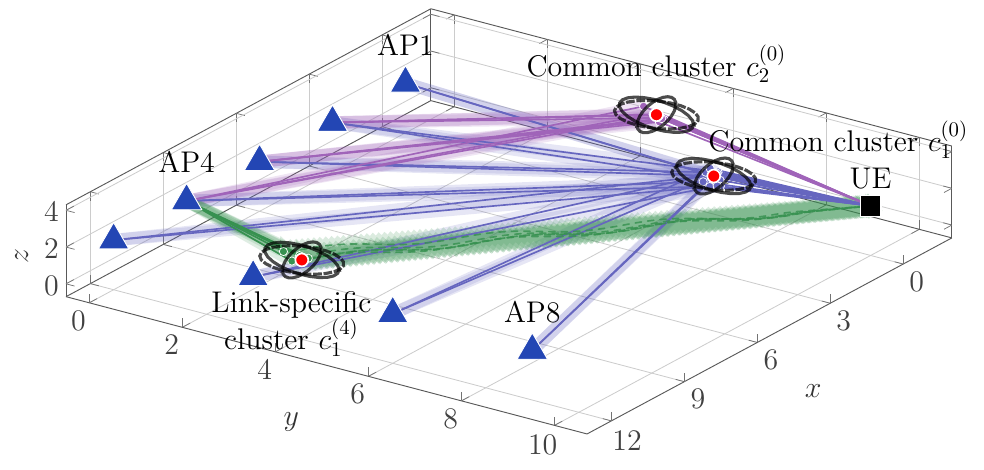}}
     \caption{Scenarios for synthetic channel generation.} 
     \label{fig:simulation_environment}
 \end{figure}

In this section, the proposed algorithm is evaluated using synthetic channels. As illustrated in Fig.~\ref{fig:simulation_environment}, we consider a \ac{dmimo} network consisting of $M=8$ \acp{ap}, each equipped with a single-polarized \ac{upa} comprising $N_{\text{R}}=2\times2$ antenna elements. For simplicity, a single-antenna \ac{ue} is assumed, and the \ac{aod} is thus excluded from the \ac{mpc} and cluster states hereafter. The signals are transmitted over a bandwidth of 400~MHz with $N_{f}=128$ frequency points.  Three clusters are defined in the environment: two common clusters $c^{(0)}_{1}$ and $c^{(0)}_{2}$, which are visible to all \acp{ap} and AP~1$\sim$4, respectively, and one link-specific cluster $c_{1}^{(4)}$, which is visible only in the AP~4--UE link. The cluster spread is set to $\boldsymbol{q}_{k}^{(0/4)}= \text{diag}((0.3~\rm{m})^2,(0.3~\rm{m})^2,(0.3~\rm{m})^2,(0.5~\rm{ns})^2)$, $k=1,2$. For each cluster $c_k^{(0/4)}$, the number $\mathcal{L}_{m}(c_k^{(0/4)})$ of associated \acp{mpc} in each AP~$m$--UE link follows a Poisson distribution with intensity $\lambda_c$, i.e.,
\begin{equation}
    p\left(\mathcal{L}_{m}(c_k^{(0/4)})=\mathcal{L}\right)=\frac{(\lambda_c)^{\mathcal{L}}e^{-\lambda_c}}{\mathcal{L}!}. 
    \label{eq: Poisson distribution}
\end{equation}
The true parameter $\boldsymbol{\theta}$ of each \ac{mpc} is generated based on~\eqref{eq: relation_cluster_center_to_mpc} with the offset following $\Delta \boldsymbol{\theta}_m\sim \mathcal{N}(\boldsymbol{0},\widetilde{\boldsymbol{q}}^{(0/4)}_{m,k}),m=1,...M$. The (single-polarized) path amplitudes are randomly generated according to $\alpha_{m,\ell}\sim \mathcal{CN}(\alpha_{m,\ell};0,q_{m,\ell}^{\alpha})$, where $q_{m,\ell}^{\alpha}$ is set to 10. The noise precision is randomly generated according to $\lambda_m\sim \text{Gamma}(\lambda_m; a_{m}^{\lambda},b^{\lambda}_m)$, where the shape parameter $a_{m}^{\lambda}$ is set as $10^3$, while the rate parameter $b^{\lambda}_m$ is calculated based on the effective \ac{snr}, which is defined as
$    \mathrm{SNR}_{\mathrm{eff},m}
    =
    10\log_{10}
    \left(    
        \mathbb{E}\!\left[|\alpha_{m,\ell}|^2\right]
        \mathbb{E}\!\left[\lambda_m\right]
    \right)
    =
    10\log_{10}
    \left(  
        q_{m,\ell}^{\alpha}
        \frac{a_m^{\lambda}}{b_m^{\lambda}}
    \right)$. The number of iterations is set to 20, which is empirically found to ensure convergence while maintaining reasonable computational complexity. The estimation accuracy of a parameter $a\in \{ \boldsymbol{\Theta},  \boldsymbol{X}^{\text{c}} \}$ is evaluated in terms of the \ac{rmse} over 500 Monte Carlo experiments.

\subsection{Multipath Estimation}
Since this section focuses on the estimation accuracy of the multipath parameters, we consider only the common cluster $c_1^{(0)}$ with $\lambda_c=10$ in~\eqref{eq: Poisson distribution}, and the signals of each MPC are assumed to be separated from the others in the simulations. For comparison, the proposed algorithm is benchmarked against existing channel parameter estimation algorithms and a theoretical performance bound, as described below.
\begin{itemize}
\item \textbf{\ac{sage}}: A high-resolution channel parameter estimation method which has been widely used in existing channel measurements, e.g.,~\cite{xu2026interacting,cai2020dynamic,liu2023shared,xu2025experimental}. It follows the \ac{ml} criterion and is performed independently for each link, with all parameters of interest obtained as point estimates.
\item \textbf{SAGE-MAP}: An extension of the conventional SAGE algorithm by incorporating prior information into multipath parameter estimation within the \ac{map} framework~\cite{chen2023high}. In our comparison, the prior information in~\eqref{eq: prior_theta} is exploited, while the corresponding cluster states are determined using the matched-filter-based method described in the initialization stage of Section~IV-C. 
\item \textbf{\Ac{pcrlb}}: The PCRLB provides a theoretical lower bound on the estimation error covariance under the Bayesian framework. The detailed derivation of the PCRLB\footnote{Since the cluster states are treated as deterministic unknowns, it is also treated as a hybrid CRLB as clarified in~\cite{ThisPaperSupplementary}.} for the considered problem is provided in Supplementary Material~\cite{ThisPaperSupplementary}, Sec.~S-II.
\item \textbf{\Ac{bmcb}}: Since the \ac{pcrlb} is generally not asymptotically attainable and its equality condition is restrictive~\cite{aharon2024asymptotically}, the \ac{bmcb}~\cite{miller1978modified} is adopted here as an additional reference. It conditions on the nuisance parameters $\{\mathbf A,\boldsymbol\lambda\}$ before averaging and, by the convexity of the matrix inverse, satisfies BMCB $\succeq$ PCRLB, thus providing a tighter benchmark. Its derivation for the considered problem is provided in Supplementary Material~\cite{ThisPaperSupplementary}, Sec.~S-II.
\end{itemize}

\begin{figure}[tb!]
     \centering
    {\includegraphics[width=0.49\textwidth]{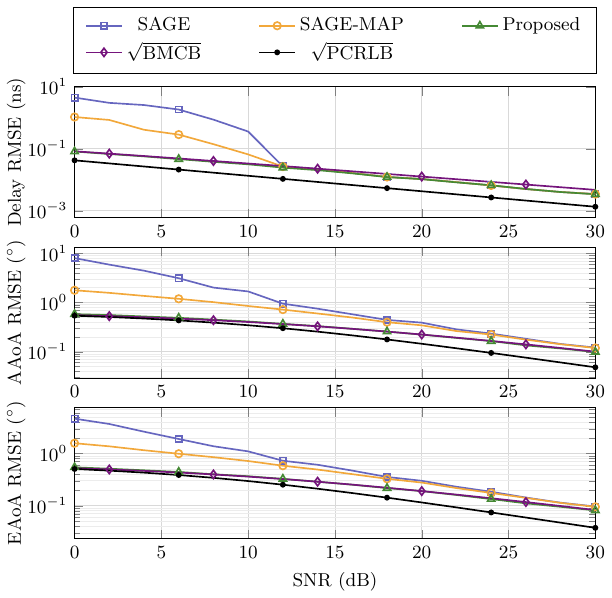}}
     \caption{Comparison of the multipath estimation \acp{rmse} achieved by the proposed algorithm and benchmark methods for delay (top), azimuth \ac{aoa} (middle), and elevation \ac{aoa} (bottom) estimation.} 
     \label{fig:rmse_pcrlb_mpc}
 \end{figure}

Fig.~\ref{fig:rmse_pcrlb_mpc} compares the \acp{rmse} of the proposed algorithm and the benchmark methods for multipath parameter estimation. Overall, the estimation errors of all methods decrease with increasing \ac{snr}. In the low-\ac{snr} regime, e.g., below $10$~dB, \ac{sage} generally exhibits the largest angle estimation errors. This is mainly because its ML-based strategy estimates the multipath parameters of each AP--UE link solely from the corresponding single-link observations, which provide limited information under low \ac{snr} and thus lead to large estimation uncertainty.
By incorporating the prior information in~\eqref{eq: prior_theta}, \ac{sage}-\ac{map} generally improves upon \ac{sage}. In particular, the cluster states inferred from multi-link observations provide cluster-conditioned information through~\eqref{eq: prior_theta}, regularizing multipath estimation when individual-link observations are noisy. Nevertheless, a considerable gap from the proposed algorithm remains in certain \ac{snr} regimes. This is mainly because \ac{sage}-\ac{map} uses the estimated cluster states only as auxiliary prior information, and produces point estimates without explicitly propagating their estimation uncertainty, making it more susceptible to estimation ambiguities.

In contrast, the proposed algorithm jointly infers the cluster states and multipath parameters, together with their associated uncertainties, within a Bayesian framework. This enables uncertainty propagation and iterative refinement between the two: improved cluster estimates provide more informative geometric structure for multipath inference, while refined multipath estimates facilitate more accurate cluster estimation. The resulting advantage is most pronounced at low and moderate \ac{snr}, where the proposed algorithm achieves \acp{rmse} close to the theoretical bounds. At high \ac{snr}, individual-link observations become sufficiently informative and dominate the estimation performance, leading \ac{sage}, \ac{sage}--\ac{map}, and the proposed algorithm to achieve comparable accuracy. 

\subsection{Clustering Performance and Localization Accuracy of Common Clusters}
\begin{figure*}[tb!]
     \centering
    {\includegraphics[width=0.99\textwidth]{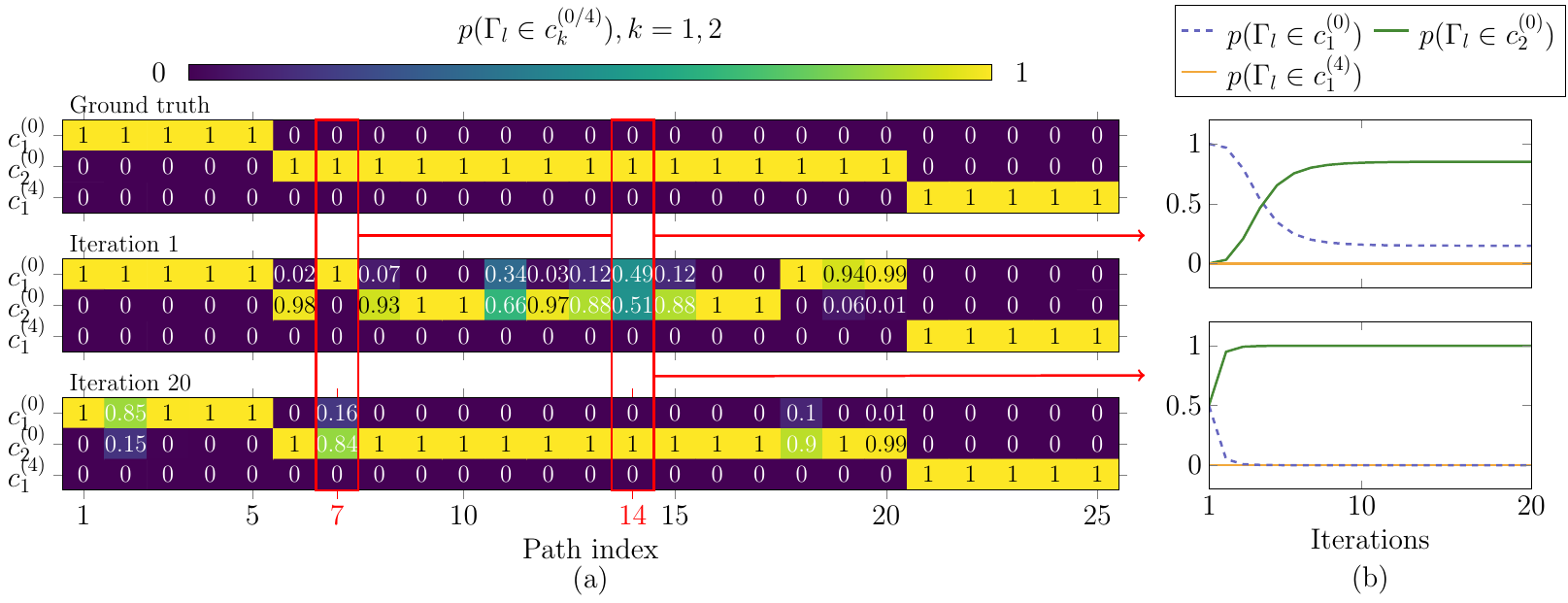}}
     \caption{Example clustering results for the \acp{mpc} in the AP~4--UE link. (a) Ground-truth path-to-cluster associations and estimated association probabilities at iterations~1 and~20. For clarity, only a subset of the \acp{mpc} is shown. (b) Evolution of the estimated association probabilities for paths~7 and~14 over the iterations.} 
     \label{fig:associationMap}
 \end{figure*}
The clustering performance is evaluated equivalently through the accuracy of the estimated path-to-cluster association variable $\Gamma_{m,\ell}$. For each AP--UE link, the numbers of \acp{mpc} associated with the three clusters $c_1^{(0)}$, $c_2^{(0)}$, and $c_1^{(4)}$ are independently drawn from Poisson distributions in~\eqref{eq: Poisson distribution} with intensities $\lambda_c=20$, $30$, and $10$, respectively. The \ac{snr} here is set to 0~dB for each link. As an example, Fig.~\ref{fig:associationMap} compares the ground-truth path-to-cluster associations with their estimates over the iterations. As shown in Fig.~\ref{fig:associationMap}(a), most paths already exhibit high posteriors for their ground-truth clusters at the first iteration, although several paths remain ambiguously associated with competing clusters. By iteration 20, most paths exhibit a dominant probability for their corresponding ground-truth clusters. Fig.~\ref{fig:associationMap}(b) further shows the evolution of the association probabilities for two representative paths. For path~7, the initial association is incorrectly dominated by $c_1^{(0)}$, which is closely spaced to $c_2^{(0)}$ in the spatial domain, as illustrated in Fig.~\ref{fig:simulation_environment}. As the iterations proceed, the probability associated with the ground-truth cluster $c_2^{(0)}$ progressively increases and eventually becomes dominant. For path~14, in contrast, the initial association is ambiguous between the two clusters, and the correct association with $c_2^{(0)}$ is identified within only a few iterations. 
 \begin{figure}[tb!]
     \centering
    {\includegraphics[width=0.49\textwidth]{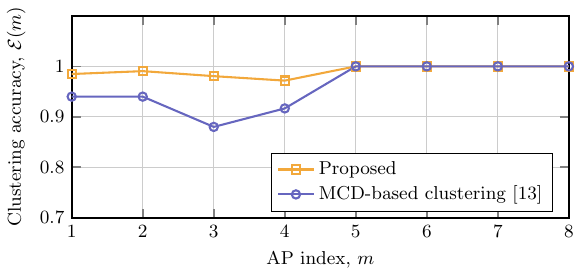}}
     \caption{Comparison of the clustering accuracy achieved by the proposed method and the benchmark across different \ac{ap}--UE links.} 
     \label{fig:clustering_accuracy}
 \end{figure}
 
Further, define the soft clustering accuracy for the $m$-th AP--UE link as $\mathcal{E}(m)=\frac{1}{\mathcal{L}_m}\sum_{\ell=1}^{\mathcal{L}_m}p(\Gamma_{m,\ell} = c_k^{*})$, where $\mathcal{L}_m$ denotes the total number of \acp{mpc} in this link, and $p(\Gamma_{m,\ell} =c_k^{*})$ is the probability that the $\ell$-th \ac{mpc} is associated with its ground-truth cluster $c_k^{*}$. The resulting accuracy across different links is shown in Fig.~\ref{fig:clustering_accuracy}, with the \ac{mcd}-based method in~\cite{cai2020dynamic} adopted as a benchmark\footnote{Note that~\cite{cai2020dynamic} did not jointly perform \ac{mpc} estimation and clustering. For comparison, its \ac{mcd}-based clustering is applied independently to each link using the \ac{mpc} estimates obtained by the proposed algorithm, with its hyperparameters manually tuned to achieve the best possible clustering performance.}. The proposed method achieves higher accuracy for the AP~1--AP~4 links. This improvement stems from its probabilistic association strategy, which better handles ambiguities between the closely spaced clusters $c_{1}^{(0)}$ and $c_{2}^{(0)}$ than the \ac{mcd}-based `hard' association.
Note that the proposed method also identifies the common clusters, a capability not provided by the benchmark because it performs clustering independently for each link.





 \begin{figure}[tb!]
 \centering
    {\includegraphics[width=0.49\textwidth]{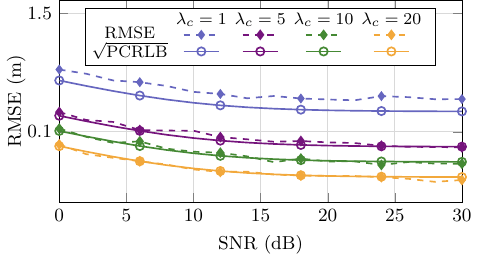}}
     \caption{\acp{rmse} of the estimated cluster spatial center and the corresponding theoretical PCRLB under different values of $\lambda_c$. Single cluster $c_1^{(0)}$ is considered in this case.} 
     \label{fig:rmse_pcrlb_clusters}
 \end{figure}
The RMSEs of the estimated spatial centers of the common clusters $c_1^{(0)}$ and $c_2^{(0)}$ are 0.19 m and 0.09 m, respectively. For the link-specific cluster $c_1^{(4)}$, whose global-domain state is not identifiable (see Section III), the RMSEs of its local delay-angle center are 0.38 ns in delay, 0.76° in azimuth, and 0.34° in elevation.
To further evaluate the localization accuracy for a common cluster, Fig.~\ref{fig:rmse_pcrlb_clusters} shows the \acp{rmse} of the estimated center of the common cluster $c_1^{(0)}$ for different \acp{snr} and values of $\lambda_c$ in~\eqref{eq: Poisson distribution}. The corresponding \acp{pcrlb} are also shown for comparison. Both metrics decrease with increasing $\lambda_c$ and \ac{snr}, as more associated MPCs and lower observation noise provide more information about the underlying cluster structure. At high \acp{snr}, however, the improvement gradually saturates, as cluster localization becomes increasingly limited by the finite number and intrinsic dispersion of the associated \acp{mpc} rather than by channel observation noise. Finally, the \acp{rmse} achieved by the proposed algorithm closely approach the corresponding \acp{pcrlb}, particularly for $\lambda_c=10$ and $20$, which are representative of practical cluster sizes~\cite{xu2025experimental,xu2026interacting}. 

\section{Experimental Validation}
\begin{figure}[t!]
     \centering
     {\includegraphics[width=0.49\textwidth]{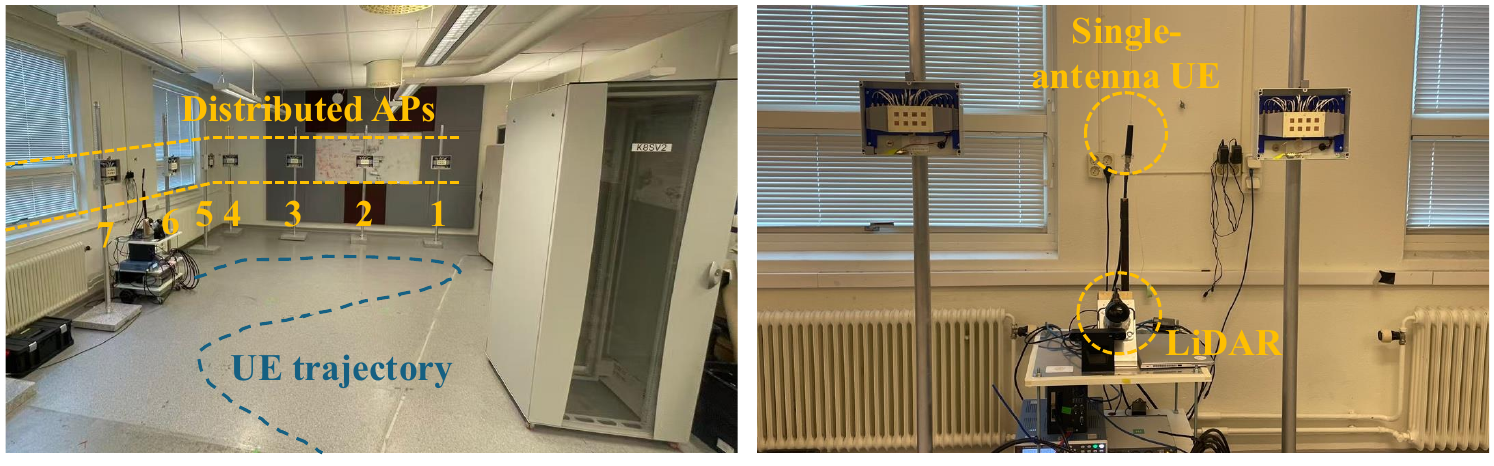}}
     \caption{Pictures of the measurement environment: the distributed \acp{ap} (left) and the single-antenna mobile \ac{ue} (right).}
     \label{fig:measurement_environment}
\end{figure}
The proposed algorithm is further evaluated in indoor \ac{dmimo} channel measurements conducted in a laboratory room at Lund University, Sweden, as illustrated in Fig.~\ref{fig:measurement_environment}. Channel sounding was performed using a \ac{dmimo} channel sounder~\cite{xu2026interacting} consisting of several \acp{upa} and a single antenna mounted on a mobile robot to mimic distributed \acp{ap} and \ac{ue} in practical systems, respectively. The \acp{ap} were phase-coherent and synchronized with the \ac{ue} using rubidium clocks. Before the measurements, a back-to-back calibration was performed to remove the responses of the measurement system, connectors, and cables. The positions, orientations, and delay biases of the individual \acp{ap} were calibrated. The measurements were conducted at a carrier frequency of 5.7~GHz over a bandwidth of 400~MHz. For the uplink channel measurements, the single-antenna user transmitted a length-1024 Zadoff--Chu sequence, while the \acp{ap} received the signals. The \ac{ue} moved along a predefined trajectory, while its locations and surrounding environment were recorded using a \ac{lidar} sensor.

The algorithm parameters are configured as follows. The maximum number of initialized \acp{mpc} for each link is set to 200, which provides a good trade-off between capturing sufficient channel information across the measured frequency bands in the rich-scattering indoor environment and limiting the computational complexity. The predefined spreads $[\boldsymbol{q}_k^{(0)}]_0$ for all initialized common clusters are set to $[\boldsymbol{q}_k^{(0)}]_0 =\text{diag}\{(1\text{m})^2,(1\text{m})^2,(0.5\text{m})^2,(10\text{ns})^2\}$. The numbers of initialized common and link-specific clusters are set to $K_0=15$ and $K_m=10$, respectively. The prior association probabilities in~\eqref{eq:association_prior} are set uniformly over all admissible clusters. Specifically, $p(\Gamma_{m,\ell}=c_k)=r_{m,\ell}^{(0/m,k)}=\frac{1}{K_0 + K_m}$, $c_k \in \mathcal{C}^{(0)} \cup \mathcal{C}^{(m)}$.
 The cluster pruning and merging threshold is set to $\delta_{\mathcal{D}}=2$ and $\boldsymbol{\delta}_{\boldsymbol{\kappa}}=[0.1\text{m},0.1\text{m},0.1\text{m},5\text{ns}]^{\text{T}}$. 
The iterations terminate when the change in the \ac{elbo} between two consecutive iterations falls below $10^{-5}$.

\begin{figure}[t!]
     \centering
     {\includegraphics[width=0.49\textwidth]{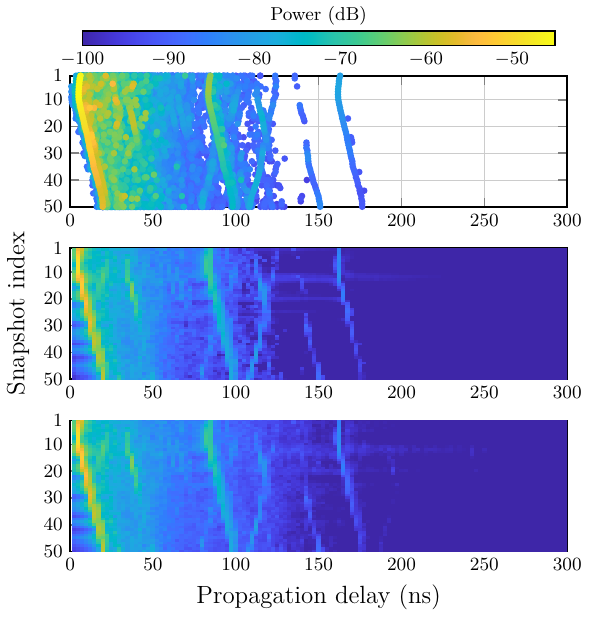}}
     \caption{Comparison of the \acp{pdp} obtained from the estimated \acp{mpc} (top), the reconstructed channel using the estimated \acp{mpc} (middle), and the original measured channel (bottom). }
     \label{fig:mea_mpc}
\end{figure}

The multipath estimation performance is first evaluated. Fig.~\ref{fig:mea_mpc} illustrates the exemplary \acp{mpc} estimated from the AP~1--UE links along the trajectory, revealing their clear delay evolution as the \ac{ue} moves. In particular, the \ac{los} path is identified by its strongest received power, and its delay evolution is consistent with the \ac{ue} first approaching AP~1 and then moving away. Several \ac{nlos} \acp{mpc} appear and disappear at certain snapshots, indicating that their birth-and-death behavior is effectively captured by the proposed algorithm. For further validation, the \ac{pdp} reconstructed from the estimated \acp{mpc} also closely agrees with the measured \ac{pdp}.


\begin{figure*}[t]
	\centering
	\subfloat[Estimated clusters beneath the ceiling.]
	{
		\begin{minipage}[tb]{0.99\columnwidth}
			\centering
			\includegraphics[width=1\textwidth]{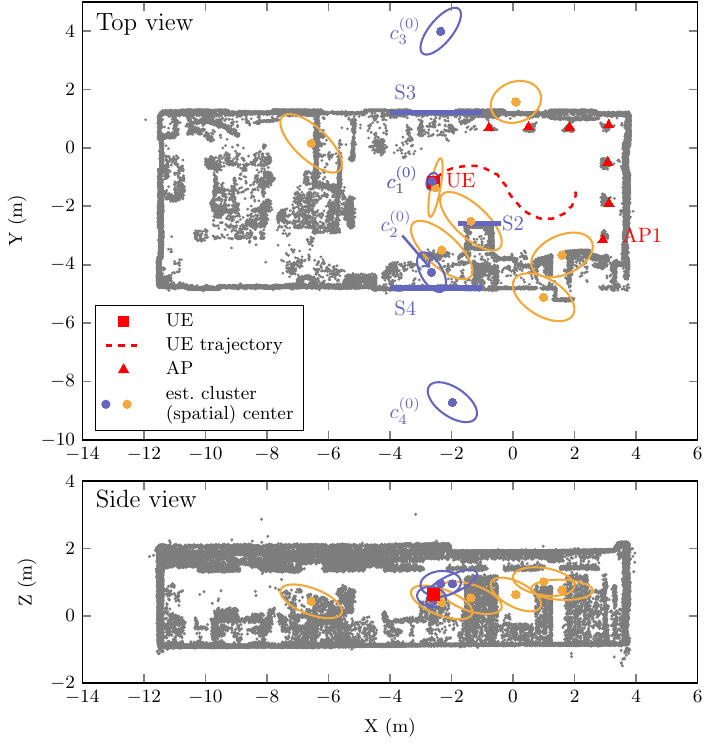}
		\end{minipage}
	}
		\subfloat[Estimated clusters from the ceiling.]
	{
		\begin{minipage}[tb]{0.99\columnwidth}
			\centering
			\includegraphics[width=1\textwidth]{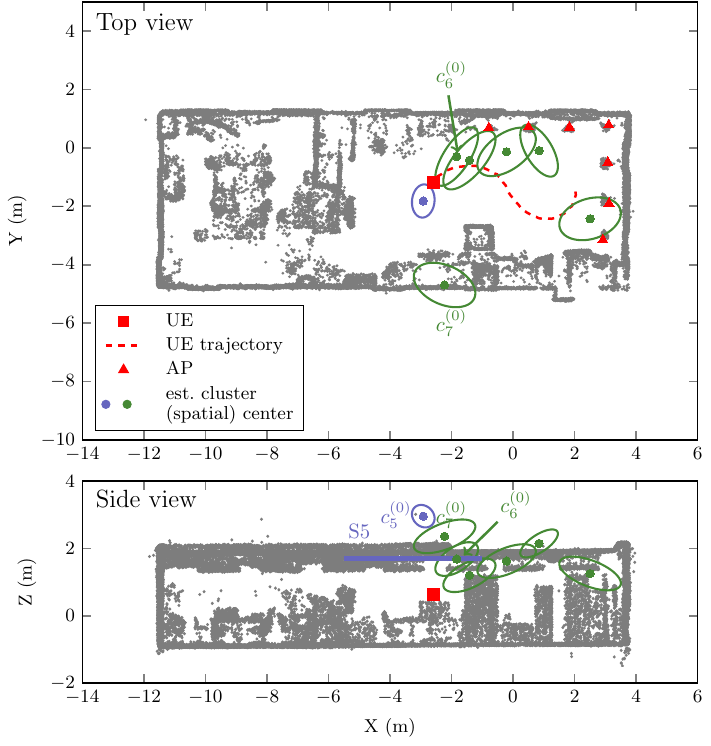}
		\end{minipage}
	}
	
	\caption{Estimated common clusters overlaid on the \ac{lidar} point cloud of the measurement environment: top view (top) and side view (bottom).}
	\label{fig:mea_clustering}
\end{figure*}

The estimated common clusters for a representative UE position are illustrated in Fig.~\ref{fig:mea_clustering}(a) and Fig.~\ref{fig:mea_clustering}(b), from both the top and side views of the room. The spatial spreads of the clusters are represented by ellipses. Most estimated cluster centers are located close to the physical objects captured by the \ac{lidar} point cloud. Particularly, a cluster is observed close to the \ac{ue}, which can be interpreted as the LoS-related cluster, i.e., $c_{1}^{(0)}$ illustrated in the figure. Interestingly, several estimated clusters lie outside the physical layout of the room. Their estimated residual propagation delays are approximately zero, consistent with a virtual-source interpretation under specular reflection. For example, the clusters $c_2^{(0)}$, $c_3^{(0)}$, $c_4^{(0)}$ shown in Fig.~\ref{fig:mea_clustering}(a) and $c_5^{(0)}$ shown in Fig.~\ref{fig:mea_clustering}(b) can reasonably be attributed to first-order reflections, as their inferred reflecting surfaces (S2, S3, S4, and S5 in the figures, respectively) are spatially consistent with the physical walls and metallic surfaces in the measurement environment. In addition, some spatially adjacent clusters are still identified as distinct because their associated residual propagation delays, $\tau^{\text{re}}$, differ significantly, indicating different propagation paths before reaching the last-hop scatterers.
\begin{figure}[t!]
     \centering
     {\includegraphics[width=0.49\textwidth]{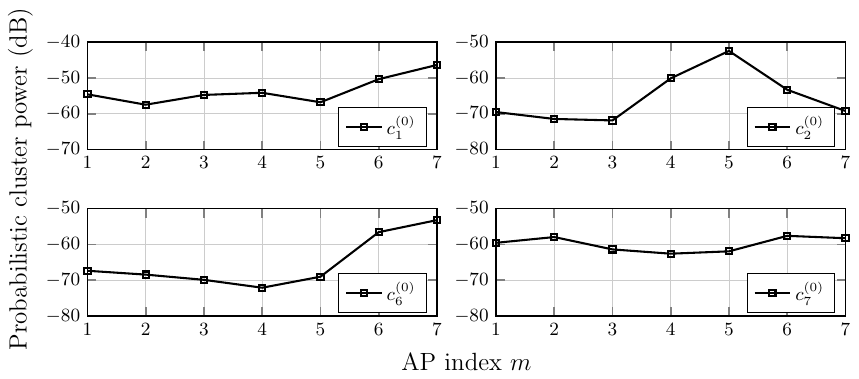}}
     \caption{Probabilistic cluster powers in~\eqref{eq: probabilistic cluster power} observed across different AP--UE links for the common clusters $c_1^{(0)}$, $c_2^{(0)}$, $c_6^{(0)}$, and $c_7^{(0)}$.}
     \label{fig:mea_cluster_power}
\end{figure}

To further evaluate the physical consistency of the identified common clusters, we define the probabilistic power of cluster $c_k^{(0)}$ observed from an \ac{ap}~$m$--UE link as the weighted sum of the powers of its associated \acp{mpc} in that link, i.e.,
\begin{equation} P_{m,k}=\sum_{\ell=1}^{ \mathcal{L}_{m}} q(\Gamma_{m,\ell}= c_k^{(0)} )\|\boldsymbol{\alpha}_{m,\ell} \|_{2}^{2}. \label{eq: probabilistic cluster power} \end{equation}
As representative examples, Fig.~\ref{fig:mea_cluster_power} shows the powers of several common clusters across different AP links. For the LoS-related cluster $c_1^{(0)}$, slightly higher powers are observed at AP~6 and AP~7, mainly due to their shorter direct-path distances to the \ac{ue}. For $c_2^{(0)}$, the powers at AP~1--3 and AP~7 are considerably lower than those at the other APs. Since this cluster is inferred to originate from a specular reflection at the metallic surface S2, AP~1--3 and AP~7 lie outside the effective reflection region and therefore receive substantially less power from this cluster. Similarly, $c_6^{(0)}$ exhibits higher powers at AP~6 and AP~7 because of its proximity to these \acp{ap}. In contrast, $c_7^{(0)}$ shows relatively uniform power levels across the AP links, with slightly lower powers at AP~3, AP~4, and AP~5 due to their longer last-hop propagation distances.
These link-dependent power variations reflect varying cluster visibility across the distributed APs and constitute a source of spatial non-stationarity.
Unlike the approaches in~\cite{tang2024joint,huang2025joint}, the proposed framework does not introduce an explicit binary visibility indicator for each cluster–\ac{ap} pair. Instead, the link-dependent contribution of a common cluster can be characterized by the posterior association probabilities and the powers of its associated MPCs. Consequently, a common cluster may exhibit strong or weak contributions across different AP–UE links. Such soft link-dependent cluster contributions provide a more spatially consistent and physically meaningful characterization of cluster visibility and the resulting spatial non-stationarity.
\begin{figure}[t!]
     \centering
     {\includegraphics[width=0.49\textwidth]{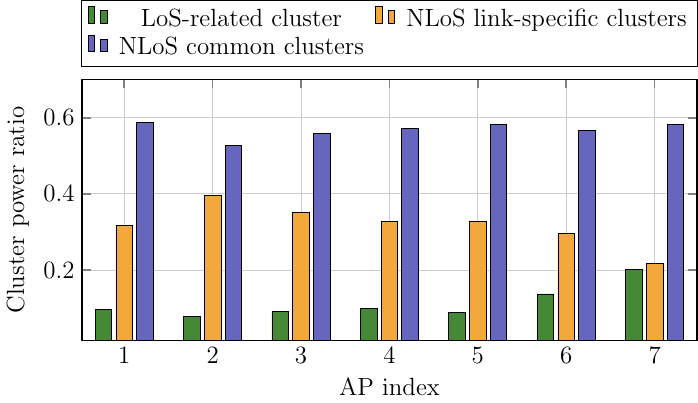}}
     \caption{Power ratio of different cluster types of the measured multi-link channels}
     \label{fig:mea_cluster_power_ratio}
\end{figure}

Since the proposed method extracts clusters for channel modeling, we finally provide an example of cluster-level characterization of the measured channels based on the extracted clusters. Specifically, the contributions of different cluster types, quantified by the cluster power ratio, are illustrated in Fig.~\ref{fig:mea_cluster_power_ratio}. Compared with the other \acp{ap}, AP~6 and AP~7 exhibit higher contributions from the LoS-related cluster. More notably, NLoS common clusters contribute more than half of the received power across all AP links, substantially exceeding the contributions from the LoS-related and NLoS link-specific clusters. This result highlights the dominant role of common clusters in the measured multi-link channels. 
\section{Conclusions}
In this work, we proposed a \ac{vbi}-based method for simultaneous multi-link multipath estimation and physical clustering, in which the clustering naturally accomplishes the identification and localization of common clusters. Within a unified Bayesian probabilistic framework, the \ac{mpc} parameters, path-to-cluster associations, and cluster states are jointly inferred. Under the mean-field approximation, the variational posterior was derived and iteratively updated through a variational \ac{em} framework. A practical initialization strategy was further developed for efficient \ac{mpc} and cluster initialization through the joint processing of multi-link signals. Numerical results based on synthetic data demonstrated that the proposed method outperformed existing \ac{mpc} estimation methods under low-\ac{snr} conditions, provided improved clustering performance for clusters close to each other, and achieved cluster localization accuracy approaching the \ac{pcrlb}.  Its application to real-world \ac{dmimo} channels further confirmed the physical consistency of the estimated \ac{mpc}s and clusters. Overall, the proposed method provides a unified approach for extracting \ac{mpc} and cluster parameters from multi-link channels, laying a foundation for spatially consistent \ac{dmimo} channel characterization.

\bibliographystyle{IEEEtran}
\bibliography{IEEEabrv,reference,Thispaper}

\appendices 
\begingroup
\section{}
\label{appendix:definition of the mapping relations}

Given a cluster $c_k$ observed from the $m$-th AP--UE link, its global-domain center $\boldsymbol{\kappa}_{k}=[\boldsymbol{p}_k,\tau^{\text{re}}_k,\boldsymbol{\Omega}_k^{\text{T}}]\transform=[\boldsymbol{p}_k,\tau^{\text{re}}_k, {\theta}_{k}^{\rm{T}},{\phi}_{k}^{\rm{T}}]\transform          $ and spread $\boldsymbol{q}_{k}\in \mathbb{R}^{6\times6}$ can be transformed into the corresponding center $\widetilde{\boldsymbol{\kappa}}_{m,k}=[\widetilde{\tau}_{m,k},\widetilde{\boldsymbol{\Omega}}_{m,k}^{\rm{R}},\widetilde{\boldsymbol{\Omega}}_{m,k}^{\rm{T}}]\transform=[\widetilde{\tau}_{m,k},\widetilde{\theta}_{m,k}^{\rm{R}},\widetilde{\phi}_{m,k}^{\rm{R}},\widetilde{\theta}_{m,k}^{\rm{T}},\widetilde{\phi}_{m,k}^{\rm{T}}]\transform$ and spread $\widetilde{\boldsymbol{q}}_{m,k}\in \mathbb{R}^{5\times5}$ in the local delay-angle domain of the $m$-th AP--UE link. For notational simplicity, the common/link-specific superscript $(0/m)$ is omitted here. Specifically,
\begin{equation}
    \widetilde{\boldsymbol{\kappa}}_{m,k} = \mathcal{G}_{\boldsymbol{\kappa}}(\boldsymbol{\kappa}_{k},\boldsymbol{x}_{m}^{\text{ap}})=\left[ \begin{array}{cc}
         \|\boldsymbol{p}_k-\boldsymbol{p}_{m}^{\text{ap}}\|_{2}\big/c+\tau^{\text{re}}_k
         \\
 \operatorname{atan2}\big(\sqrt{(\widetilde{x}_{m,k})^2+(\widetilde{y}_{m,k})^2},\,\widetilde{z}_{m,k}\big)\\
\operatorname{atan2}\big(\widetilde{y}_{m,k},\,\widetilde{x}_{m,k}\big)\\
                  {\theta}_{k}^{\rm{T}}\\
                  {\phi}_{k}^{\rm{T}}
    \end{array}\right]
    \label{eq: cluster center transformation}
\end{equation}
where $c$ denotes the speed of light, and
$    \widetilde{\boldsymbol{p}}_{m,k}:=\left[
    \widetilde{x}_{m,k},
         \widetilde{y}_{m,k},
         \widetilde{z}_{m,k}\right]\transform =R(\boldsymbol{r}_{m}^{\text{ap}})(\boldsymbol{p}_k-\boldsymbol{p}_{m}^{\text{ap}})$
transforms the spatial cluster center $\boldsymbol{p}_k$ defined in the \ac{gcs} to the \ac{lcs} of the AP~$m$. $R(\boldsymbol{r}_{m}^{\text{ap}})$ defines the rotation matrix.
For the spread mapping, the nonlinear transformation in~\eqref{eq: cluster center transformation} is locally linearized around the center $\boldsymbol{\kappa}_{k}$. Let
$    \boldsymbol{J}_{m,k}
    :=
    \left.
    \frac{\partial \mathcal{G}_{\boldsymbol{\kappa}}(\boldsymbol{\kappa}_{k},\boldsymbol{x}_{m}^{\text{ap}})}
    {\partial \boldsymbol{\kappa}}
    \right|_{\boldsymbol{\kappa}_{k}}$
denote the Jacobian matrix of the mapping $\mathcal{G}_{\boldsymbol{\kappa}}(\cdot)$. Then, under the first-order approximation,
\begin{equation}
    \widetilde{\boldsymbol{q}}_{m,k}= \mathcal{G}_{\boldsymbol{q}}(\boldsymbol{\kappa}_k,\boldsymbol{q}_k,\boldsymbol{x}_{m}^{\text{ap}})=\boldsymbol{J}_{m,k}\boldsymbol{q}_k[\boldsymbol{J}_{m,k}]\transform.
\end{equation}
\endgroup

\ifCLASSOPTIONcaptionsoff
  \newpage
\fi



\section*{Supplementary material}

# Supplementary Material: Simultaneous Multipath Estimation and Physical Cluster Identification for Distributed MIMO Channel Characterization

Yingjie Xu, Xuesong Cai, Sara Willhammar, and Fredrik Tufvesson
Department of Electrical and Information Technology, Lund University, Lund, Sweden
State Key Laboratory of Photonics and Communications, School of Electronics, Peking University, Beijing, China

This manuscript provides detailed derivations of the posterior updates in the variational E-step and the theoretical estimation performance bounds associated with the publication “Simultaneous Multipath Estimation and Physical Cluster Identification for Distributed MIMO Channel Characterization” [S1] by the same authors.

## S-I. Posterior Update Derivations for the Variational E-Step

### A. $q(\boldsymbol{\alpha}_{m,\ell})$

The optimal $q(\boldsymbol{\alpha}_{m,\ell})$ of (19) is given by

$$\begin{aligned} \ln q\left(\boldsymbol{\alpha}_{m,\ell}\right) = \mathbb{E}_{q_{-\boldsymbol{\alpha}_{m,\ell}}} \Big[ & \ln p\left(\boldsymbol{y}_m \mid \boldsymbol{\theta}_{m,1:L_m}, \boldsymbol{\alpha}_{m,1:L_m}, \lambda_m\right) \\ & + \ln p\left(\boldsymbol{\alpha}_{m,\ell}\right) \Big] + \text{const.} \end{aligned} \tag{S1}$$

Based on $q(\boldsymbol{\alpha}_{m,\ell}) = \mathcal{CN}(\boldsymbol{\alpha}_{m,\ell}; \boldsymbol{\mu}^{\boldsymbol{\alpha}}_{m,\ell}, \boldsymbol{\Sigma}^{\boldsymbol{\alpha}}_{m,\ell})$ and the observation model (7), (S1) can be further formulated as

$$\begin{aligned} & \ln q(\boldsymbol{\alpha}_{m,\ell}) \\ & = -\boldsymbol{\alpha}^{\mathrm{H}}_{m,\ell} \left( [\boldsymbol{q}^{\boldsymbol{\alpha}}_{m,\ell}]^{-1} + \bar{\lambda}_m \mathbb{E}_{q(\boldsymbol{\theta}_{m,\ell})} \left[ \boldsymbol{B}^{\mathrm{H}}(\boldsymbol{\theta}_{m,\ell}) \boldsymbol{B}(\boldsymbol{\theta}_{m,\ell}) \right] \right) \boldsymbol{\alpha}_{m,\ell} \\ & \quad + 2\bar{\lambda}_m \operatorname{Re} \left\{ \boldsymbol{\alpha}^{\mathrm{H}}_{m,\ell} \overline{\boldsymbol{B}}^{\mathrm{H}}_{m,\ell} \boldsymbol{r}_{m,\ell} \right\} + \text{const}, \end{aligned} \tag{S2}$$

where

$$\bar{\lambda}_m := \mathbb{E}_{q(\lambda_m)}[\lambda_m] = a^q_m / b^q_m, \tag{S3}$$

$$\overline{\boldsymbol{B}}_{m,\ell} := \mathbb{E}_{q(\boldsymbol{\theta}_{m,\ell})} \left[ \boldsymbol{B}(\boldsymbol{\theta}_{m,\ell}) \right], \tag{S4}$$

$$\boldsymbol{r}_{m,\ell} := \boldsymbol{y}_m - \sum_{\ell' \neq \ell} \overline{\boldsymbol{B}}_{m,\ell'} \boldsymbol{\mu}^{\alpha}_{m,\ell'}. \tag{S5}$$

Clearly,

$$\boldsymbol{\Sigma}^{\alpha}_{m,\ell} = \left( [\boldsymbol{q}^{\boldsymbol{\alpha}}_{m,\ell}]^{-1} + \bar{\lambda}_m \mathbb{E}_{q(\boldsymbol{\theta}_{m,\ell})} \left[ \boldsymbol{B}^{\mathrm{H}}(\boldsymbol{\theta}_{m,\ell}) \boldsymbol{B}(\boldsymbol{\theta}_{m,\ell}) \right] \right)^{-1}. \tag{S6}$$

$$\boldsymbol{\mu}^{\alpha}_{m,\ell} = \bar{\lambda}_m \boldsymbol{\Sigma}^{\alpha}_{m,\ell} \overline{\boldsymbol{B}}^{\mathrm{H}}_{m,\ell} \boldsymbol{r}_{m,\ell}. \tag{S7}$$

### B. $q(\Gamma_{m,\ell})$

The optimal $q(\Gamma_{m,\ell})$ of (19) is given by

$$\begin{aligned} \ln q(\Gamma_{m,\ell}) = \mathbb{E}_{q_{-\Gamma_{m,\ell}}} \Big[ & \ln p\left(\boldsymbol{\theta}_{m,\ell} \mid \Gamma_{m,\ell}, \boldsymbol{X}^{\mathrm{c}}\right) \\ & + \ln p(\Gamma_{m,\ell}) \Big] + \text{const.} \end{aligned} \tag{S8}$$

For a candidate cluster $c_k \in \mathcal{C}^{(0)} \cup \mathcal{C}^{(m)}$, setting $\Gamma_{m,\ell} = c_k$ gives

$$\begin{aligned} & \ln q(\Gamma_{m,\ell} = c^{(0/m)}_k) = \ln p(\Gamma_{m,\ell} = c^{(0/m)}_k) \\ & \quad + \mathbb{E}_{q(\boldsymbol{\theta}_{m,\ell})} \left[ \ln \mathcal{N} \left( \boldsymbol{\theta}_{m,\ell}; \widetilde{\boldsymbol{\kappa}}^{(0/m)}_{m,k}, \widetilde{\boldsymbol{q}}^{(0/m)}_{m,k} \right) \right] + \text{const.} \end{aligned} \tag{S9}$$

Knowing $q(\boldsymbol{\theta}_{m,\ell}) = \mathcal{N}(\boldsymbol{\theta}_{m,\ell}; \boldsymbol{\mu}^{\theta}_{m,\ell}, \boldsymbol{\Sigma}^{\theta}_{m,\ell})$, the expectation in (S9) can be evaluated as

$$\begin{aligned} & \mathbb{E}_{q(\boldsymbol{\theta}_{m,\ell})} \left[ \ln \mathcal{N} \left( \boldsymbol{\theta}_{m,\ell}; \widetilde{\boldsymbol{\kappa}}^{(0/m)}_{m,k}, \widetilde{\boldsymbol{q}}^{(0/m)}_{m,k} \right) \right] \\ & = -\frac{1}{2} \Big[ \ln \left| \widetilde{\boldsymbol{q}}^{(0/m)}_{m,k} \right| + \operatorname{tr} \left[ [\widetilde{\boldsymbol{q}}^{(0/m)}_{m,k}]^{-1} \boldsymbol{\Sigma}^{\theta}_{m,\ell} \right] \\ & \quad + \left( \boldsymbol{\mu}^{\theta}_{m,\ell} - \widetilde{\boldsymbol{\kappa}}^{(0/m)}_{m,k} \right)^{T} [\widetilde{\boldsymbol{q}}^{(0/m)}_{m,k}]^{-1} \left( \boldsymbol{\mu}^{\theta}_{m,\ell} - \widetilde{\boldsymbol{\kappa}}^{(0/m)}_{m,k} \right) \Big] + \text{const} \\ & = \eta_{m,\ell}(\boldsymbol{c}^{(0/m)}_k) + \text{const.} \end{aligned} \tag{S10}$$

Substituting (S10) into (S9) yields

$$\begin{aligned} q\left(\Gamma_{m,\ell} = c^{(0/m)}_k\right) & \propto p(\Gamma_{m,\ell} = c^{(0/m)}_k) \exp \left\{ \eta_{m,\ell} \left( \boldsymbol{c}^{(0/m)}_k \right) \right\} \\ & = r^{(0/m,k)}_{m,\ell} \exp \left\{ \eta_{m,\ell} \left( \boldsymbol{c}^{(0/m)}_k \right) \right\}. \end{aligned} \tag{S11}$$

Then the final form (24) and the normalization factor (25) can be easily obtained by normalizing (S11) over all candidate clusters in $\mathcal{C}^{(0)} \cup \mathcal{C}^{(m)}$.

### C. $q(\boldsymbol{\theta}_{m,\ell})$

To approximately solve (28), we employ the variational Laplace approximation [S2]. Define the variational energy associated with $\boldsymbol{\theta}_{m,\ell}$ as

$$\begin{aligned} \mathcal{V}_{m,\ell}\left(\boldsymbol{\theta}_{m,\ell}\right) := \mathbb{E}_{q_{-\boldsymbol{\theta}_{m,\ell}}} \Big[ & \ln p\left(\boldsymbol{y}_m \mid \boldsymbol{\theta}_{m,1:L_m}, \boldsymbol{\alpha}_{m,1:L_m}, \lambda_m\right) \\ & + \ln p\left(\boldsymbol{\theta}_{m,\ell} \mid \Gamma_{m,\ell}, \boldsymbol{X}^{\mathrm{c}}\right) \Big]. \end{aligned} \tag{S12}$$

Consequently, $\ln \widetilde{q}(\boldsymbol{\theta}_{m,\ell}) = \mathcal{V}_{m,\ell}(\boldsymbol{\theta}_{m,\ell}) + \text{const}$. Based on (7) and (4), $\mathcal{V}_{m,\ell}\left(\boldsymbol{\theta}_{m,\ell}\right)$ can be further formulated as

$$\begin{aligned} \mathcal{V}_{m,\ell}\left(\boldsymbol{\theta}_{m,\ell}\right) = {} & 2\bar{\lambda}_m \operatorname{Re} \left\{ \left(\boldsymbol{\mu}^{\boldsymbol{\alpha}}_{m,\ell}\right)^{\mathrm{H}} \boldsymbol{B}^{\mathrm{H}}\left(\boldsymbol{\theta}_{m,\ell}\right) \boldsymbol{r}_{m,\ell} \right\} \\ & - \bar{\lambda}_m \operatorname{tr} \left[ \boldsymbol{S}^{\boldsymbol{\alpha}}_{m,\ell} \boldsymbol{B}^{\mathrm{H}}\left(\boldsymbol{\theta}_{m,\ell}\right) \boldsymbol{B}\left(\boldsymbol{\theta}_{m,\ell}\right) \right] \\ & - \frac{1}{2} \sum_{c_k \in \mathcal{C}^{(0)} \cup \mathcal{C}^{(m)}} \rho^{(0/m,k)}_{m,\ell} \left( \boldsymbol{\theta}_{m,\ell} - \widetilde{\boldsymbol{\kappa}}^{(0/m)}_{m,k} \right)^{\mathrm{T}} \\ & \quad \cdot \left( \widetilde{\boldsymbol{q}}^{(0/m)}_{m,k} \right)^{-1} \left( \boldsymbol{\theta}_{m,\ell} - \widetilde{\boldsymbol{\kappa}}^{(0/m)}_{m,k} \right) + \text{const}, \end{aligned} \tag{S13}$$

where $\boldsymbol{S}_{m,\ell}^{\boldsymbol{\alpha}} := \boldsymbol{\Sigma}_{m,\ell}^{\boldsymbol{\alpha}} + \boldsymbol{\mu}_{m,\ell}^{\boldsymbol{\alpha}} \left(\boldsymbol{\mu}_{m,\ell}^{\boldsymbol{\alpha}}\right)^{\mathrm{H}}$, $\boldsymbol{r}_{m,\ell}$ is the variational residual defined above, and $\rho_{m,\ell}^{(0/m,k)}$ is given by (24). Under the variational Laplace approximation [S2], $\mathcal{V}_{m,\ell}(\boldsymbol{\theta}_{m,\ell})$ is locally approximated by a quadratic function around its mode. Accordingly, the variational mean is determined as

$$\boldsymbol{\mu}_{m,\ell}^{\theta} = \underset{\boldsymbol{\theta}_{m,\ell}}{\arg\max}\, \mathcal{V}_{m,\ell}\left(\boldsymbol{\theta}_{m,\ell}\right). \tag{S14}$$

The corresponding variational covariance is obtained from its Hessian as

$$\boldsymbol{\Sigma}_{m,\ell}^{\theta} = -\left[\nabla_{\boldsymbol{\theta}_{m,\ell}}^{2} \mathcal{V}_{m,\ell}\left(\boldsymbol{\theta}_{m,\ell}\right)\Big|_{\boldsymbol{\theta}_{m,\ell}=\boldsymbol{\mu}_{m,\ell}^{\theta}}\right]^{-1}. \tag{S15}$$

### *D.* $q(\lambda_m)$

The optimal $q(\lambda_m)$ of (19) is given by

$$\begin{aligned} \ln q(\lambda_m) = \mathbb{E}_{q_{-\lambda_m}} \big[ &\ln p(\boldsymbol{y}_m \mid \boldsymbol{\theta}_{m,1:\mathcal{L}_m}, \boldsymbol{\alpha}_{m,1:\mathcal{L}_m}, \lambda_m) \\ &+ \ln p(\lambda_m) \big] + \text{const.} \end{aligned} \tag{S16}$$

Since $\boldsymbol{\gamma}_m = \lambda_m^{-1} \boldsymbol{I}$, the likelihood in (7) can be expressed, up to terms independent of $\lambda_m$, as

$$\begin{aligned} &\ln p(\boldsymbol{y}_m \mid \boldsymbol{\theta}_{m,1:L_m}, \boldsymbol{\alpha}_{m,1:L_m}, \lambda_m) \\ &\quad = D_m \ln \lambda_m - \lambda_m \left\| \boldsymbol{y}_m - \sum_{\ell=1}^{L_m} \boldsymbol{B}(\boldsymbol{\theta}_{m,\ell}) \boldsymbol{\alpha}_{m,\ell} \right\|_{\mathrm{F}}^{2} + \text{const.} \end{aligned} \tag{S17}$$

Meanwhile, from the Gamma prior in (6),

$$\ln p(\lambda_m) = (a_m^{\lambda} - 1) \ln \lambda_m - b_m^{\lambda} \lambda_m + \text{const} \tag{S18}$$

Substituting (S17) and (S18) into (S16) gives

$$\begin{aligned} &\ln q(\lambda_m) \\ &= \left(a_m^{\lambda} + D_m - 1\right) \ln \lambda_m \\ &\quad - \left( b_m^{\lambda} + \mathbb{E}_{q(\boldsymbol{\theta},\boldsymbol{\alpha})} \left[ \| \boldsymbol{y}_m - \sum_{\ell=1}^{L_m} \boldsymbol{B}(\boldsymbol{\theta}_{m,\ell}) \boldsymbol{\alpha}_{m,\ell} \|_{\mathrm{F}}^{2} \right] \right) \lambda_m + \text{const.} \\ &= \left(a_m^{\lambda} + D_m - 1\right) \ln \lambda_m - \left(b_m^{\lambda} + \epsilon_m\right) \lambda_m + \text{const.} \end{aligned} \tag{S19}$$

Therefore, $q(\lambda_m)$ is a Gamma distribution $q(\lambda_m) = \text{Gamma}(\lambda_m; a_m^q, b_m^q)$ with

$$a_m^q = a_m^{\lambda} + D_m, \tag{S20}$$

$$b_m^q = b_m^{\lambda} + \epsilon_m, \tag{S21}$$

## S-II. Derivation of posterior Cramér–Rao lower bound (PCRLB) and Bayesian Miller-Chang bound (BMCB)

For the PCRLB and BMCB evaluation, we focus, for tractability, on the single-polarization scenario in which a single common cluster, $c_1^{(0)}$, is considered. The number of multipath components (MPCs) associated with the cluster at the $m$-th AP–UE link is denoted by $\mathcal{L}_m$. For notational simplicity, the cluster index $k = 1$ and the common-cluster superscript ‘0’ are omitted where no ambiguity arises in the following derivations. We further focus on deriving the theoretical bounds for the MPC parameters, $\boldsymbol{\Theta} = \{\boldsymbol{\theta}_{m,\ell}\}_{m=1,\ell=1}^{M,\mathcal{L}_m}$, and the cluster center $\boldsymbol{\kappa}$, while all other unknown parameters are treated as nuisance parameters.

First, the Bayesian Fisher Information Matrix (FIM) is given by [S3]

$$\begin{aligned} \boldsymbol{F} &= -\mathbb{E}_{\boldsymbol{Y},\boldsymbol{\Theta},\boldsymbol{A},\boldsymbol{\lambda}|\boldsymbol{\kappa},\boldsymbol{q}} \left[ \nabla^2 \log p(\boldsymbol{Y}, \boldsymbol{\Theta}, \boldsymbol{A}, \boldsymbol{\lambda} | \boldsymbol{\kappa}, \boldsymbol{q}) \right] \\ &= \begin{bmatrix} \boldsymbol{F}_{\boldsymbol{\Theta}\boldsymbol{\Theta}} & \boldsymbol{F}_{\boldsymbol{\Theta}\boldsymbol{\kappa}} & \boldsymbol{F}_{\boldsymbol{\Theta}\boldsymbol{q}} & \boldsymbol{F}_{\boldsymbol{\Theta}\boldsymbol{A}} & \boldsymbol{F}_{\boldsymbol{\Theta}\boldsymbol{\lambda}} \\ \boldsymbol{F}_{\boldsymbol{\kappa}\boldsymbol{\Theta}} & \boldsymbol{F}_{\boldsymbol{\kappa}\boldsymbol{\kappa}} & \boldsymbol{F}_{\boldsymbol{\kappa}\boldsymbol{q}} & \boldsymbol{F}_{\boldsymbol{\kappa}\boldsymbol{A}} & \boldsymbol{F}_{\boldsymbol{\kappa}\boldsymbol{\lambda}} \\ \boldsymbol{F}_{\boldsymbol{q}\boldsymbol{\Theta}} & \boldsymbol{F}_{\boldsymbol{q}\boldsymbol{\kappa}} & \boldsymbol{F}_{\boldsymbol{q}\boldsymbol{q}} & \boldsymbol{F}_{\boldsymbol{q}\boldsymbol{A}} & \boldsymbol{F}_{\boldsymbol{q}\boldsymbol{\lambda}} \\ \boldsymbol{F}_{\boldsymbol{A}\boldsymbol{\Theta}} & \boldsymbol{F}_{\boldsymbol{A}\boldsymbol{\kappa}} & \boldsymbol{F}_{\boldsymbol{A}\boldsymbol{q}} & \boldsymbol{F}_{\boldsymbol{A}\boldsymbol{A}} & \boldsymbol{F}_{\boldsymbol{A}\boldsymbol{\lambda}} \\ \boldsymbol{F}_{\boldsymbol{\lambda}\boldsymbol{\Theta}} & \boldsymbol{F}_{\boldsymbol{\lambda}\boldsymbol{\kappa}} & \boldsymbol{F}_{\boldsymbol{\lambda}\boldsymbol{q}} & \boldsymbol{F}_{\boldsymbol{\lambda}\boldsymbol{A}} & \boldsymbol{F}_{\boldsymbol{\lambda}\boldsymbol{\lambda}} \end{bmatrix}. \end{aligned} \tag{S22}$$

The amplitudes $\boldsymbol{A}$ are independently distributed according to the zero-mean complex Gaussian prior in (5), while the observation noise is zero-mean Gaussian and independent of the amplitudes. It therefore follows that the expected cross-information between $\boldsymbol{\Theta}$ and $\boldsymbol{A}$ vanishes, i.e.,

$$\boldsymbol{F}_{\boldsymbol{\Theta}\boldsymbol{A}} = (\boldsymbol{F}_{\boldsymbol{A}\boldsymbol{\Theta}})^{\mathrm{T}} = \boldsymbol{0}. \tag{S23}$$

Moreover, since $\boldsymbol{\lambda}$ only parameterizes the observation-noise covariance, whereas $\boldsymbol{\Theta}$ and $\boldsymbol{A}$ parameterize the observation mean, their expected cross-information with $\boldsymbol{\lambda}$ vanishes due to the zero-mean observation residual, yielding

$$\boldsymbol{F}_{\boldsymbol{\Theta}\boldsymbol{\lambda}} = (\boldsymbol{F}_{\boldsymbol{\lambda}\boldsymbol{\Theta}})^{\mathrm{T}} = \boldsymbol{0}, \tag{S24}$$

$$\boldsymbol{F}_{\boldsymbol{A}\boldsymbol{\lambda}} = (\boldsymbol{F}_{\boldsymbol{\lambda}\boldsymbol{A}})^{\mathrm{T}} = \boldsymbol{0}. \tag{S25}$$

Furthermore, $\boldsymbol{\kappa}$ and $\boldsymbol{q}$ appear only in the cluster-conditioned prior $p(\boldsymbol{\Theta}|\boldsymbol{\kappa}, \boldsymbol{q})$, and are therefore Fisher-orthogonal to $\boldsymbol{A}$ and $\boldsymbol{\lambda}$, such that

$$\boldsymbol{F}_{\boldsymbol{A}\boldsymbol{\kappa}} = (\boldsymbol{F}_{\boldsymbol{\kappa}\boldsymbol{A}})^{\mathrm{T}} = \boldsymbol{0}, \quad \boldsymbol{F}_{\boldsymbol{A}\boldsymbol{q}} = (\boldsymbol{F}_{\boldsymbol{q}\boldsymbol{A}})^{\mathrm{T}} = \boldsymbol{0}, \tag{S26}$$

$$\boldsymbol{F}_{\boldsymbol{\lambda}\boldsymbol{\kappa}} = (\boldsymbol{F}_{\boldsymbol{\kappa}\boldsymbol{\lambda}})^{\mathrm{T}} = \boldsymbol{0}, \quad \boldsymbol{F}_{\boldsymbol{\lambda}\boldsymbol{q}} = (\boldsymbol{F}_{\boldsymbol{q}\boldsymbol{\lambda}})^{\mathrm{T}} = \boldsymbol{0}. \tag{S27}$$

Consequently, the complete FIM has a block-diagonal structure

$$\boldsymbol{F} = \begin{bmatrix} \boldsymbol{F}_{\boldsymbol{\Theta}\boldsymbol{\Theta}} & \boldsymbol{F}_{\boldsymbol{\Theta}\boldsymbol{\kappa}} & \boldsymbol{F}_{\boldsymbol{\Theta}\boldsymbol{q}} & \boldsymbol{0} & \boldsymbol{0} \\ \boldsymbol{F}_{\boldsymbol{\kappa}\boldsymbol{\Theta}} & \boldsymbol{F}_{\boldsymbol{\kappa}\boldsymbol{\kappa}} & \boldsymbol{F}_{\boldsymbol{\kappa}\boldsymbol{q}} & \boldsymbol{0} & \boldsymbol{0} \\ \boldsymbol{F}_{\boldsymbol{q}\boldsymbol{\Theta}} & \boldsymbol{F}_{\boldsymbol{q}\boldsymbol{\kappa}} & \boldsymbol{F}_{\boldsymbol{q}\boldsymbol{q}} & \boldsymbol{0} & \boldsymbol{0} \\ \boldsymbol{0} & \boldsymbol{0} & \boldsymbol{0} & \boldsymbol{F}_{\boldsymbol{A}\boldsymbol{A}} & \boldsymbol{0} \\ \boldsymbol{0} & \boldsymbol{0} & \boldsymbol{0} & \boldsymbol{0} & \boldsymbol{F}_{\boldsymbol{\lambda}\boldsymbol{\lambda}} \end{bmatrix}. \tag{S28}$$

Hence, treating $\boldsymbol{A}$ and $\boldsymbol{\lambda}$ as nuisance parameters does not introduce any Schur-complement correction to the information associated with $\{\boldsymbol{\Theta}, \boldsymbol{\kappa}, \boldsymbol{q}\}$. The equivalent FIM for $\{\boldsymbol{\Theta}, \boldsymbol{\kappa}, \boldsymbol{q}\}$ is therefore

$$\boldsymbol{F} = \begin{bmatrix} \boldsymbol{F}_{\boldsymbol{\Theta}\boldsymbol{\Theta}} & \boldsymbol{F}_{\boldsymbol{\Theta}\boldsymbol{\kappa}} & \boldsymbol{F}_{\boldsymbol{\Theta}\boldsymbol{q}} \\ \boldsymbol{F}_{\boldsymbol{\kappa}\boldsymbol{\Theta}} & \boldsymbol{F}_{\boldsymbol{\kappa}\boldsymbol{\kappa}} & \boldsymbol{F}_{\boldsymbol{\kappa}\boldsymbol{q}} \\ \boldsymbol{F}_{\boldsymbol{q}\boldsymbol{\Theta}} & \boldsymbol{F}_{\boldsymbol{q}\boldsymbol{\kappa}} & \boldsymbol{F}_{\boldsymbol{q}\boldsymbol{q}} \end{bmatrix}. \tag{S29}$$

Each block in (S29) is derived as follows.

*1) $\boldsymbol{F}_{\boldsymbol{\Theta\Theta}}$:* For an MPC associated with the cluster $c_1^{(0)}$, its information is given by

$$\boldsymbol{F}_{\boldsymbol{\theta}_{m,\ell}\boldsymbol{\theta}_{m,\ell}} = \boldsymbol{F}^{\text{obs}}_{\boldsymbol{\theta}_{m,\ell}\boldsymbol{\theta}_{m,\ell}} + \boldsymbol{F}^{\text{pri}}_{\boldsymbol{\theta}_{m,\ell}\boldsymbol{\theta}_{m,\ell}}, \tag{S30}$$

where

$$\boldsymbol{F}^{\text{obs}}_{\theta_{m,\ell},\theta_{m,\ell}} = 2\frac{a_m^\lambda}{b_m^\lambda} q_{m,\ell}^\alpha \mathbb{E}\left[\operatorname{Re}\left\{\left(\frac{\partial \mathbf{B}(\boldsymbol{\theta}_{m,\ell})}{\partial \boldsymbol{\theta}_{m,\ell}^T}\right)^{\mathrm{H}}\left(\frac{\partial \mathbf{B}(\boldsymbol{\theta}_{m,\ell})}{\partial \boldsymbol{\theta}_{m,\ell}^T}\right)\right\}\right]. \tag{S31}$$

From (4), $\boldsymbol{F}^{\text{pri}}_{\boldsymbol{\theta}_{m,\ell}\boldsymbol{\theta}_{m,\ell}}$ follows directly as $\boldsymbol{F}^{\text{pri}}_{\boldsymbol{\theta}_{m,\ell}\boldsymbol{\theta}_{m,\ell}} = [\widetilde{\boldsymbol{q}}_m]^{-1}$. For two different MPCs, the conditional observation cross-information is proportional to $\alpha_{m,\ell}^* \alpha_{m',\ell'}$. Since the amplitudes are independent and zero-mean, $\mathbb{E}[\alpha_{m,\ell}^* \alpha_{m',\ell'}] = 0, \ell \neq \ell'$, and therefore $\boldsymbol{F}_{\theta_{m,\ell},\theta_{m',\ell'}} = 0$. Accordingly, $\boldsymbol{F}_{\boldsymbol{\Theta\Theta}}$ is formed by placing (S30) along its block diagonal.

*2) $\boldsymbol{F}_{\boldsymbol{\Theta\kappa}}$ and $\boldsymbol{F}_{\boldsymbol{\kappa\Theta}}$:* The likelihood in (7) does not depend directly on $\boldsymbol{\kappa}$. Hence, $\boldsymbol{F}_{\boldsymbol{\Theta\kappa}}$ arises solely from the cluster-conditioned prior in (4). Using the Jacobian $\boldsymbol{J}_m$ (we omit the index $k = 1$) derived in Appendix A yields

$$\boldsymbol{F}_{\boldsymbol{\theta}_{m,\ell},\boldsymbol{\kappa}} = -(\widetilde{\boldsymbol{q}}_m)^{-1}\boldsymbol{J}_m. \tag{S32}$$

Then $\boldsymbol{F}_{\boldsymbol{\Theta\kappa}}$ is obtained by stacking (S32) over all associated MPCs, with $\boldsymbol{F}_{\boldsymbol{\Theta\kappa}} = (\boldsymbol{F}_{\boldsymbol{\kappa\Theta}})^{\mathrm{T}}$.

*3) $\boldsymbol{F}_{\boldsymbol{\kappa\kappa}}$:* For the $i$-th and $j$-th entries of $\boldsymbol{\kappa}$,

$$\begin{aligned}
[\mathbf{F}_{\boldsymbol{\kappa\kappa}}]_{i,j} = \sum_{m=1}^{M}\sum_{\ell \in c_k^{(0)}} &\Bigg[ [\mathbf{J}_m]_{:,i}^{\mathrm{T}} (\widetilde{\mathbf{q}}_m)^{-1} [\mathbf{J}_m]_{:,j} \\
&+ \frac{1}{2}\operatorname{tr}\left( (\widetilde{\mathbf{q}}_m)^{-1} \frac{\partial \widetilde{\mathbf{q}}_m}{\partial [\boldsymbol{\kappa}_k]_i} \times (\widetilde{\mathbf{q}}_m)^{-1} \frac{\partial \widetilde{\mathbf{q}}_m}{\partial [\boldsymbol{\kappa}_k]_j} \right)\Bigg].
\end{aligned} \tag{S33}$$

*4) $\boldsymbol{F}_{\boldsymbol{\Theta q}}$:* For an associated MPC characterized by $\boldsymbol{\theta}_{m,\ell} \sim \mathcal{N}(\widetilde{\boldsymbol{\kappa}}_m, \widetilde{\mathbf{q}}_m)$, we have

$$-\mathbb{E}\left[\frac{\partial^2 \log p(\boldsymbol{\theta}_{m,\ell} \mid c_k^{(0)})}{\partial \boldsymbol{\theta}_{m,\ell}\, \partial [\mathbf{q}_k]_r}\right] \propto \mathbb{E}[\boldsymbol{\theta}_{m,\ell} - \widetilde{\boldsymbol{\kappa}}_m] = \mathbf{0}. \tag{S34}$$

That is, the expected cross-information between $\boldsymbol{\theta}_{m,\ell}$ and $\boldsymbol{q}$ vanishes, implying that the corresponding cross-information block $\boldsymbol{F}_{\boldsymbol{\Theta q}}$ is zero.

*5) $\boldsymbol{F}_{\boldsymbol{\kappa q}}$ and $\boldsymbol{F}_{\boldsymbol{qq}}$ :* According to the definition of FIM, the $(i, r)$-th and $(r, s)$-th entries of $\boldsymbol{F}_{\boldsymbol{\kappa q}}$ and $\boldsymbol{F}_{\boldsymbol{qq}}$, respectively, can be expressed as

$$[\mathbf{F}_{\boldsymbol{\kappa},\mathbf{q}}]_{i,r} = \frac{1}{2}\sum_{m=1}^{M}\sum_{\ell \in c_k^{(0)}} \operatorname{tr}\left[ (\widetilde{\mathbf{q}}_m)^{-1} \frac{\partial \widetilde{\mathbf{q}}_m}{\partial [\boldsymbol{\kappa}_k]_i} (\widetilde{\mathbf{q}}_m)^{-1} \frac{\partial \widetilde{\mathbf{q}}_m}{\partial [\mathbf{q}]_r} \right], \tag{S35}$$

$$[\mathbf{F}_{\mathbf{q},\mathbf{q}}]_{r,s} = \frac{1}{2}\sum_{m=1}^{M}\sum_{\ell \in c_k^{(0)}} \operatorname{tr}\left[ (\widetilde{\mathbf{q}}_m)^{-1} \frac{\partial \widetilde{\mathbf{q}}_m}{\partial [\mathbf{q}]_r} (\widetilde{\mathbf{q}}_m)^{-1} \frac{\partial \widetilde{\mathbf{q}}_m}{\partial [\mathbf{q}]_s} \right]. \tag{S36}$$

Here, $[\boldsymbol{q}]_r$ denotes the $r$-th independent parameter of the symmetric cluster-spread matrix $\boldsymbol{q}$. Treating $\boldsymbol{q}$ as a nuisance parameter and applying the Schur complement [S4], the equivalent FIM for $\{\boldsymbol{\Theta}, \boldsymbol{\kappa}\}$ is given by

$$\widetilde{\boldsymbol{F}} = \begin{bmatrix} \boldsymbol{F}_{\boldsymbol{\Theta\Theta}} & \boldsymbol{F}_{\boldsymbol{\Theta\kappa}} \\ \boldsymbol{F}_{\boldsymbol{\kappa\Theta}} & \boldsymbol{F}_{\boldsymbol{\kappa\kappa}} - \boldsymbol{F}_{\boldsymbol{\kappa q}}[\boldsymbol{F}_{\boldsymbol{qq}}]^{-1}\boldsymbol{F}_{\boldsymbol{q\kappa}} \end{bmatrix}. \tag{S37}$$

The PCRLB then follows directly from (S37) as[1]

$$\text{PCRLB} = [\widetilde{\boldsymbol{F}}]^{-1}. \tag{S38}$$

The plotted bounds are obtained by first averaging the corresponding variances over all MPCs and then taking the square root, in the same way as the RMSEs in Fig. 5 are computed. In particular, taking $\tau$ as an example, the bound is calculated as

$$\sqrt{\mathrm{PCRLB}_\tau} = \sqrt{\sum_{m=1}^{M}\sum_{\ell=1}^{\mathcal{L}_m} \left[\widetilde{\boldsymbol{F}}^{-1}\right]_{\tau_{m,\ell},\tau_{m,\ell}} / \sum_{m=1}^{M} \mathcal{L}_m}. \tag{S39}$$

For common-cluster localization, the position-error lower bound is obtained from the $\boldsymbol{\kappa}$ block as

$$\sqrt{\mathrm{PCRLB}_{\mathbf{p}}} = \sqrt{\operatorname{tr}\left(\left[\widetilde{\boldsymbol{F}}^{-1}\right]_{\boldsymbol{pp}}\right)}. \tag{S40}$$

Different from the PCRLB, where the Bayesian Fisher information is first averaged over the random nuisance parameters, the BMCB is obtained by first conditioning on their realizations and subsequently averaging the resulting conditional Bayesian bounds. For a given realization $\boldsymbol{A}, \boldsymbol{\lambda}$, the conditional Bayesian FIM of $\{\boldsymbol{\Theta}, \boldsymbol{\kappa}, \boldsymbol{q}\}$ is

$$\boldsymbol{F}(\boldsymbol{A}, \boldsymbol{\lambda}) = -\mathbb{E}_{\boldsymbol{Y},\boldsymbol{\Theta}|\boldsymbol{A},\boldsymbol{\lambda}}\left[\nabla^2_{\{\boldsymbol{\Theta},\boldsymbol{\kappa},\boldsymbol{q}\}} \log p(\boldsymbol{Y}, \boldsymbol{\Theta}|\boldsymbol{\kappa}, \boldsymbol{q}, \boldsymbol{A}, \boldsymbol{\lambda})\right]. \tag{S41}$$

Since conditioning on $\{\boldsymbol{A}, \boldsymbol{\lambda}\}$ does not affect the cluster-conditioned prior $p(\boldsymbol{\Theta}|\boldsymbol{\kappa}, \boldsymbol{q})$, all prior-related information blocks in (S32)–(S36) remain unchanged. Hence, only the observation contribution to $\mathbf{F}_{\boldsymbol{\Theta\Theta}}$ is reformulated. For the $\ell$-th MPC at the $m$-th AP–UE link,

$$\begin{aligned}
&\boldsymbol{F}^{\mathrm{obs}}_{\theta_{m,\ell},\theta_{m,\ell}}(\boldsymbol{A}, \boldsymbol{\lambda}) \\
&\quad = 2\lambda_m |\alpha_{m,\ell}|^2 \mathbb{E}\left[\operatorname{Re}\left\{\left(\frac{\partial \mathbf{B}(\boldsymbol{\theta}_{m,\ell})}{\partial \boldsymbol{\theta}_{m,\ell}^T}\right)^{\mathrm{H}}\left(\frac{\partial \mathbf{B}(\boldsymbol{\theta}_{m,\ell})}{\partial \boldsymbol{\theta}_{m,\ell}^T}\right)\right\}\right].
\end{aligned} \tag{S42}$$

Consistent with the simulation setup in Section V-A, where the signal of each MPC is separated from the others, the observation cross-information between distinct MPCs vanishes, namely, $\boldsymbol{F}^{\text{obs}}_{\boldsymbol{\theta}_{m,\ell},\boldsymbol{\theta}_{m,\ell'}}(\boldsymbol{A}, \boldsymbol{\lambda}) = \mathbf{0}$, $\ell \neq \ell'$. Accordingly, the conditional $\mathbf{F}_{\boldsymbol{\Theta\Theta}}$ retains a block-diagonal structure, with its diagonal blocks given by (S42) plus $\boldsymbol{F}^{\text{pri}}_{\boldsymbol{\theta}_{m,\ell}\boldsymbol{\theta}_{m,\ell}}$. The conditional equivalent FIM $\widetilde{\boldsymbol{F}}(\boldsymbol{A}, \boldsymbol{\lambda})$ for $\{\boldsymbol{\Theta}, \boldsymbol{\kappa}\}$ is then reformulated by inserting (S42) into (S37). The BMCB is obtained by averaging the inverse conditional information matrix over the random amplitudes and noise precisions,

$$\text{BMCB} = \mathbb{E}_{\boldsymbol{A},\boldsymbol{\lambda}}\left[[\widetilde{\boldsymbol{F}}(\boldsymbol{A}, \boldsymbol{\lambda})]^{-1}\right] \tag{S43}$$

Consistent with the root mean square error (RMSE) metric in (S39), the delay bound is reported as

$$\sqrt{\text{BMCB}_\tau} = \sqrt{\frac{1}{\sum_{m=1}^{M} \mathcal{L}_m} \sum_{m=1}^{M}\sum_{\ell=1}^{\mathcal{L}_m} [\text{BMCB}]_{\tau_{m,\ell},\tau_{m,\ell}}}. \tag{S44}$$

[1] Note that $\boldsymbol{\kappa}$ and $\boldsymbol{q}$ are treated as deterministic unknowns in (S29), whereas $\boldsymbol{\Theta}$, $\boldsymbol{A}$, and $\boldsymbol{\lambda}$ are random. Strictly speaking, the resulting bound is thus a hybrid Cramér–Rao bound [S5], whose $\boldsymbol{\kappa}$-block applies to estimators that are unbiased with respect to $\boldsymbol{\kappa}$.



\end{document}